\documentclass[a4paper,UKenglish,cleveref]{lipics-v2021}

\usepackage{mathtools}

\title{Termination is Decidable for Linear Constraint Loops over the Reals}

\author{Toghrul Karimov}{Max Planck Institute for Software Systems, Saarland Informatics Campus, Saarbr\"ucken, Germany}{}{https://orcid.org/0000-0002-9405-2332}{}
\author{Jo\"el Ouaknine}{Max Planck Institute for Software Systems, Saarland Informatics Campus, Saarbr\"ucken, Germany}{}{https://orcid.org/0000-0003-0031-9356}{}
\author{James Worrell}{University of Oxford, Oxford, UK}{}{https://orcid.org/0000-0001-8151-2443}{}
\authorrunning{T. Karimov, J. Ouaknine, and J. Worrell}
\Copyright{Toghrul Karimov, Jo\"el Ouaknine, and James Worrell}
\hideLIPIcs

\newcommand{\R}{\mathbb{R}}
\newcommand{\Q}{\mathbb{Q}}
\newcommand{\Z}{\mathbb{Z}}

\newcommand{\N}{\mathbb{N}}
\newcommand{\Rplus}{\mathbb{R}_{\ge 0}}
\newcommand{\rec}{\operatorname{Rec}}
\newcommand{\cone}{\operatorname{Cone}}
\newcommand{\lin}{\operatorname{Lin}}

\newcommand{\Span}{\operatorname{Span}}
\newcommand{\conv}{\operatorname{Conv}}

\renewcommand{\ker}{\operatorname{Ker}}
\renewcommand{\dim}{\operatorname{Dim}}
\renewcommand{\deg}{\operatorname{Deg}}
\newcommand{\supp}{\operatorname{Supp}}

\newcommand{\realpart}{\operatorname{Re}}
\newcommand{\imagpart}{\operatorname{Im}}
\newcommand{\norm}[1]{\lVert #1\rVert}

\newcommand{\seq}[1]{(#1)_{n \in \N}}

\begin{document}
\nolinenumbers
\maketitle

\begin{abstract}
A linear constraint loop over $d$ variables is given by a system $A x + B x' \ge c$ of $k$ linear inequalities with rational coefficients.
We prove that over both the reals and the rationals it is decidable whether every run from every initial state is finite.
Over the reals we show by a single induction on $d$ that such a loop admits either an infinite run with an exponential-polynomial closed form or a ranking function.
In the former case the loop admits a recurrent set which is a translate of a cone generated by at most $d$ vectors.
In the latter case we partition the state space into finitely many ordered regions and use one ratio of affine functions on each region.
Over the rationals we obtain a complete class of ranking functions by allowing the denominator on each region to be the maximum of finitely many affine functions.
Alternatively, a single ratio of quadratic polynomials per region suffices.
We also discuss undecidability of termination over the integers.
\end{abstract}

\section{Introduction}\label{sec:introduction}

\emph{Linear constraint loops} are non-deterministic loops defined by a linear system $A x + B x' \ge c$, where $A, B$ are matrices and $x, x'$ are vectors representing the program state, i.e., the values of the program variables.
The interpretation is that the program can transition from $x$ to $x'$ via a single loop iteration if and only if the linear system above is satisfied.
The \emph{termination problem} is to find an algorithm that, given $A, B, c$, decides whether every run from every initial state is finite.
Equivalently, we ask whether no infinite sequence $\seq{x_n}$ of states exists such that $(x_n, x_{n + 1})$ is a valid transition for all $n$.
We study termination over $\R$, and return to the cases of $\Q$ and $\Z$ in \Cref{sec:rationals,sec:rational-rankings,sec:integers}.

For \emph{deterministic} loops with affine updates, termination over the reals with strict linear guards was shown decidable by Tiwari~\cite{Tiwari2004}.
Braverman~\cite{Braverman2006} extended decidability to arbitrary inequalities as well as loops over the rationals.
Over the integers decidability of termination was shown by Hosseini et al.~\cite{HosseiniOuaknineWorrell2019}.
A key ingredient in all these works is the fact that for deterministic loops every infinite run admits, on a tail, a closed form in terms of exponential-polynomial functions.
This closed form arises from the Jordan decomposition of the update matrix of the loop.

Without the determinacy assumption the problem is more difficult.
Leike and Heizmann~\cite{LeikeHeizmann2018} introduced \emph{geometric non-termination arguments}, which finitely specify certain infinite runs.
Using this notion they recovered the above-mentioned result of Tiwari.
Guilmant et al.~\cite{GuilmantEtAl2024} showed that a non-deterministic loop with at most two variables does not terminate if and only if it admits a conic witness with a fixed number of parameters.
This gives decidability in dimension two by a reduction to the first-order theory of the reals.

In this work we show decidability in arbitrary dimension.
We prove that every non-terminating loop admits an infinite run with an exponential-polynomial closed form, which we call a \emph{regular run}.
Suppose now that the loop has no regular run.
How can we conclude that it has no infinite run at all?
In trying to construct a regular run we obtain instead a \emph{ranking function}, i.e., a function to a well-ordered set that decreases strictly at every transition.
Regular runs and the corresponding conic witnesses thus play a role dual to that of our ranking functions.
Clearly a loop cannot admit both.
We show by a single induction on the number of variables that it must admit one of the two.

For a survey of termination problems for non-deterministic linear loops we refer to Ben-Amram et al.~\cite{BenAmramEtAl2026}.
Termination from a given starting state, already for deterministic linear loops, is connected to difficult questions in number theory~\cite{karimov2022s}.

\subsection{Overview of our results}
\label{sec:overview}

Given $A, B \in \Q^{k \times d}$ and $c \in \Q^k$, define
\[
  K = \{(x, x') \colon A x + B x' \ge c\} \subseteq \R^{2d}.
\]
Note that $K$ is a closed and convex polyhedron that completely specifies the given loop.
Assuming $K$ is non-empty, the Minkowski--Weyl theorem gives
\[
  K = D + H
\]
where $D$ is a compact polyhedron and
\[
  H = \{(x, x') \colon A x + B x' \ge 0\}
\]
is the \emph{recession cone} of $K$.
Call a sequence $\seq{x_n}$ in $\R^d$ \emph{regular} if
\begin{equation}
  \label{eq:regular-definition}
  x_n = \sum_{j = 1}^{s} \mu_j^n p_j(n)\, ,
\end{equation}
where each $p_j$ is a non-zero vector-valued polynomial, the $\mu_j$ are pairwise distinct, and $\mu_j > 0$ for all $j$.
We call $\mu_j$ a \emph{rate} of the sequence.
A constant non-zero sequence is regular with a single rate $1$, and we allow the empty sum for the zero sequence.
A regular run is always infinite.

Consider the two loops $K_+$ and $K_-$ given respectively by the two choices of sign in
\begin{equation}\label{eq:two-loops}
    x \ge 1, \qquad y \ge 0, \qquad x' = 2 x, \qquad y' = 2 y \pm x .
\end{equation}
Starting at $(1, 0)$ we obtain the regular run $\seq{(2^n, n 2^{n - 1})}$ of $K_+$.
What happens if we change the sign?
In $K_-$ both $x$ and $y$ may increase in one step.
However,
\[
     \frac{y'}{x'} = \frac{y}{x} - \frac12 .
\]
Thus from $(x, y)$ in the guard we can make at most $\lfloor 2 y / x \rfloor$ transitions within the guard.

How do we use such quotients in general?
We partition $\R^d$ into finitely many \emph{regions} $C_1, \ldots, C_l$, each given by a conjunction of affine inequalities, some of which may be strict.
The partition is \emph{ordered} in the sense that a transition from $C_i$ to $C_j$ is possible only if $i \le j$.
On $C_i$ we choose affine forms $f_i \ge 0$, $g_i \ge 1$ and a number $r_i \ge 1$.
We require that on every transition $(x, x')$ within $C_i$,
\[
    g_i(x') \ge r_i g_i(x), \qquad f_i(x') \le r_i f_i(x) - g_i(x) .
\]
Then $h_i = r_i f_i/g_i$ decreases by at least one on every such transition.
For example, on the guard of $K_-$ take $f_i(x, y) = y$, $g_i(x, y) = x$ and $r_i = 2$.
On entering a later region the new quotient may have arbitrarily large value.
We therefore assign to $x \in C_i$ the rank
\begin{equation}\label{eq:overview-ranking}
   \biggl(l - i,\ \biggl\lfloor \frac{r_i f_i(x)}{g_i(x)} \biggr\rfloor\biggr)
\end{equation}
in lexicographically ordered $\N^2$.

Our main result is the following.
\begin{theorem}\label{thm:main}
Termination is decidable for linear constraint loops over the reals.
If $K$ does not terminate, it has a regular run with all rates at least $1$.
If $K$ terminates, it has a ranking function of the form~\eqref{eq:overview-ranking}.
\end{theorem}

What changes over $\Q$?
We now allow Boolean combinations of affine inequalities to define the regions in $\Q^d$.
On each region we take
\[
    h(x) = \frac{f(x)}{\max\{g_1(x), \ldots, g_n(x)\}}
\]
for affine forms $f, g_1, \ldots, g_n$, where $f$ is non-negative and the maximum is positive throughout the region.
The comparisons between the $g_j$ divide the region into \emph{pieces}, on each of which $h$ is a quotient of two affine forms.
The pieces need not be visited in any particular order.
In particular, a run may alternate between two pieces, and $h$ must decrease by at least one at each such step.
In dimension two, two pieces per region suffice and are sometimes necessary.
Already in dimension three a single region may require exponentially many pieces in the bit length of the loop.

Can we use a single quotient on each region without distinguishing pieces?
We can do so if we allow quotients of quadratic polynomials.
In fact we can take
\[
    h(x) = \frac{f(x)^2}{g_1(x)^2 + g_2(x)^2}
\]
for affine forms $f, g_1, g_2$ with $g_1, g_2$ never simultaneously zero on the region.
In \Cref{sec:rational-rankings} we prove completeness of both classes over $\Q$.

\subsection{The proof}\label{sec:proof-overview}

How do we construct a regular run?
We first show how to do so if the loop admits a sufficiently slowly growing run.
Call a sequence $\seq{x_n}$ \emph{sub-exponential} if $\norm{x_n} = O(r^n)$ for every $r > 1$.

\begin{theorem}
  \label{thm:sub-exponential}
  A linear constraint loop $K$ has a sub-exponential run if and only if it has a polynomial run $\seq{z_n}$.
  Existence of such a polynomial run is decidable, and it can be effectively constructed when it exists.
\end{theorem}

The test in \Cref{thm:sub-exponential} is a linear programme.
Unfortunately, even in $K_+$ every infinite run grows at least exponentially, since $x$ doubles at each step.
Could we scale down the states so that every run becomes sub-exponential, obtain a polynomial run, and then scale up?

By how much should we scale down?
Call $\rho \ge 0$ an \emph{eigenvalue} of $H$ if $(v, \rho v) \in H$ for some $v \ne 0$.
For simplicity, suppose $K$ is non-empty and has bounded successors, and the set $W$ of initial states of infinite $H$-runs is non-zero and pointed.
We deal with the remaining cases separately.
In \Cref{sec:eigenvalues} we show that $H$ has a largest eigenvalue $\sigma$ and that every infinite run $\seq{x_n}$ of $K$ satisfies $\norm{x_n} = O(1 + \rho^n)$ for every $\rho > \sigma$.
Thus if $\sigma \le 1$ we can apply \Cref{thm:sub-exponential} directly.

Suppose now that $\sigma > 1$.
Given any infinite $K$-run $\seq{x_n}$, writing $x_n = \sigma^n z_n$ gives a sub-exponential sequence $\seq{z_n}$.
There is a difficulty, however.
The constraints on successive states have become
\[
      A z_n + \sigma B z_{n + 1} \ge \sigma^{-n} c .
\]
The right-hand side depends on $n$.
Since it tends to zero, let us first replace it by zero, i.e., consider the loop
\[
      S = H / \sigma = \{(z, z') \colon A z + \sigma B z' \ge 0\}.
\]
Every infinite run of $S$ is sub-exponential.

What is the best that we can do using polynomial runs in $S$?
For instance, both loops in~\eqref{eq:two-loops} have $\sigma = 2$.
Writing $(u, v)$ for the scaled state, we obtain
\[
    u \ge 0, \qquad v \ge 0, \qquad u' = u, \qquad v' = v \pm u/2 .
\]
With the plus sign we can take $(u_n, v_n) = (1, n/2)$ and recover the run of $K_+$ given above.
With the minus sign every infinite run has $u_n = 0$ for all $n$.
Scaling up, we can satisfy the constraint $y \ge 0$ with arbitrarily large slack, but what are we to do about $x \ge 1$?

In general let $I$ consist of the inequalities tight on every polynomial $S$-run.
We can construct a single polynomial $S$-run $\seq{z_n}$ with slack at least one on every other inequality.
Scaling up gives an $H$-run $q_n = \sigma^n z_n$.
If we can satisfy the affine inequalities in $I$ by a sequence growing strictly more slowly than $\sigma^n$, we can simply add this sequence to $\seq{q_n}$ and take a tail.

We obtain a lower-dimensional loop $P$ by quotienting $K$ by a non-zero subspace defined by the equations on $I$.
A regular $P$-run with rates in $[1,\sigma)$ will suffice.
Why can we not apply induction directly to $P$?
In $K_-$ we quotient out the $y$-axis and obtain $x \ge 1$, $x' = 2 x$.
This loop has an infinite run, but every such run grows too fast.

We therefore construct an auxiliary loop $\widehat P_\sigma$ in the same dimension as $P$.
From a regular run of this loop with rates at least $1$ we obtain one of $P$ by changing each rate $r$ to $\sigma r/(\sigma - 1 + r)$ and adjusting the polynomial factors.
The new rates belong to $[1, \sigma)$, as required.

What if $\widehat P_\sigma$ terminates?
So far we have only given a sufficient condition for constructing a regular run of $K$.
How do we now exclude an arbitrary infinite run of $K$?
It is at this point that we strengthen the induction hypothesis.
We ask for either a regular run or a certificate of termination of $\widehat P_\sigma$.
The certificate consists of lists of non-negative multipliers, one for each of a sequence of adjacent intervals covering $[1, \infty]$.
The same change of rates gives us lists for $K$ up to $\sigma$.
We obtain the missing list on $[\sigma, \infty]$ from the very fact that the inequalities in $I$ are tight on every polynomial $S$-run.
In \Cref{sec:determinisation} we show how to construct a ranking function from the lists.

\subsection{Bounds and decidability}

The induction bounds the number of multiplier lists by $d$ for $d \ge 1$.
It gives no bound in terms of $d$ and $k$ on the lengths of the lists or on the degrees of the polynomial factors of a regular run.
We consider the two questions separately.

How can we use a regular run to decide termination?
Write $\Delta(K)$ for the set of increments $x' - x$ of transitions in $K$ and recall that $W$ is the set of initial states of infinite $H$-runs.
In \Cref{sec:compression} we show that $K$ has an infinite run if and only if $\Delta(K)$ meets $W$.
Indeed, the successive increments of a regular run with rates at least $1$ form an $H$-run on a tail.
Conversely, if $(x, x') \in K$ and $x' - x$ starts an infinite $H$-run, adding the partial sums of this run to $x$ gives an infinite $K$-run.
By compressing the sequence of increments we obtain the following result.

\begin{theorem}\label{thm:overview-cone}
A linear constraint loop $K$ in dimension $d$ is non-terminating if and only if there exist $x \in \R^d$ and $G \in \R^{d \times m}$, with $0 \le m \le d$, such that the translated cone
\[
  C = x + G \Rplus^m
\]
admits an affine map $F \colon C \to C$ satisfying $(z, F(z)) \in K$ for every $z \in C$.
\end{theorem}

Thus $C$ is \emph{recurrent} for $K$, i.e., every element of $C$ has a $K$-successor in $C$.
Moreover, a single affine update suffices to produce an infinite run, whereas a ranking function must work for every possible choice of successor.
Decidability follows by expressing existence of such a witness as an existential formula over the reals, with a number of variables depending only on $d$ (see \cite{GoliasovaKarimov2026} for the idea).
Thus when the dimension $d$ is fixed, termination can be decided in polynomial time~\cite[Chapter~14]{BasuPollackRoy2006}.

The uncompressed lists yield ranking functions with at most $d$ distinct rates $r_i$ for $d \ge 1$.
To bound the number of regions, we allow more rates.
In \Cref{sec:list-compression} we show that we can then shorten each list to at most $d + 1$ rows.
For fixed $d$ this gives $O(k^d)$ regions defined by $O(k^d)$ hyperplanes in total.
In \Cref{sec:ranking-trees} we show how to check a ranking one affine inequality at a time.

In \Cref{sec:rationals} we show that an infinite rational run exists if and only if there exists a non-empty recurrent set open relative to a rational affine space.
This gives a decision procedure, and termination can be certified using at most $d + 1$ rankings of real loops.
From these we construct the ranking functions on the rational states of $K$ described in \Cref{sec:overview}.

\section{Preliminaries}\label{sec:preliminaries}

State vectors are column vectors, and $\norm{\cdot}$ denotes the Euclidean norm.
We interpret vector and matrix inequalities entrywise.
We write $\mathbf{1}$ for the vector of all ones.

\subsection{Relations and polyhedral geometry}

A relation on $\R^d$ is a set $R \subseteq \R^d \times \R^d$.
We identify the latter with $\R^{2d}$.
The set of successors of $x \in \R^d$ in $R$ is $R(x) \coloneqq \{x' \colon (x, x') \in R\}$.
The relation has \emph{bounded successors} if $R(x)$ is bounded for every $x$.

A \emph{run} of $R$ is a finite or infinite sequence whose consecutive states form transitions of $R$.
The length of a finite run is its number of transitions.
Write $\mathcal{D}_j(R)$ for the states that start a finite run of length $j$, and $\mathcal{D}_\infty(R)$ for the set of the states that start an infinite run.
We set $\mathcal{D}_0(R) = \R^d$.
A set $C$ is \emph{recurrent for $R$} if every $x \in C$ has a successor in $C$.
A non-empty recurrent set certifies the existence of an infinite run.

A polyhedron is an intersection of finitely many closed affine half-spaces, which is always closed and convex.
A \emph{linear constraint loop} in dimension $d \ge 0$ is a relation
\[
  K = \{(x, x') \in \R^{2d} \colon A x + B x' \ge c\},
\]
where $A, B \in \R^{k \times d}$ and $c \in \R^k$.
Note that $K$ is a polyhedron.
For a polyhedron $P$, its \emph{recession cone} is
\[
  \rec(P) = \{v \colon p + t v \in P \text{ for every } p \in P \text{ and } t \ge 0\}.
\]
Throughout the paper we write $H$ for $\rec(K)$.
Assuming $K$ is non-empty, we have
\[
  H = \{(x, x') \colon A x + B x' \ge 0\}.
\]
Write $\cone(S)$ for the set of finite non-negative linear combinations of vectors in $S$, with $\cone(\varnothing) = \{0\}$.
Note that our cones are always convex.
Write $\conv(S)$ for the convex hull of $S$.
For a cone $C$, its \emph{lineality space} $\lin(C) = C \cap (-C)$ is the largest vector space contained in $C$.
The cone is \emph{pointed} if $\lin(C) = \{0\}$.
A \emph{cone relation} is a cone $V \subseteq \R^{2d}$.
By the Minkowski--Weyl decomposition, every polyhedral $K$ can be written as
\begin{equation}\label{eq:mw}
  K = D + H
\end{equation}
where $D$ is a compact polyhedron and $H = \rec(K)$.
An image of a polyhedron under a linear map remains a polyhedron.

Call $R$ a \emph{linear relation} if it is a linear subspace of $\R^{2d}$.

\begin{lemma}\label{lem:linear-domain}
Let $R$ be a linear relation and $E = \mathcal{D}_\infty(R)$.
Then $E = \mathcal{D}_d(R)$ and there exists a linear map $T \colon E \to E$ such that, for every $x \in E$,
\[
    R(x) \cap E = T(x) + \bigl(R(0) \cap E\bigr).
\]
\end{lemma}

\begin{proof}
The spaces $\mathcal{D}_j(R)$ form a decreasing sequence of subspaces starting with $\R^d$.
As soon as two successive spaces coincide, the common space is recurrent for $R$ and hence equals $E$.
This happens after at most $d$ strict inclusions.
Choose a successor in $E$ for each element of a basis of $E$ and extend linearly to obtain $T$.
The formula follows by subtracting the transition $(x, T(x))$.
\end{proof}

\subsection{Loops with (un)bounded successors}

Let $K = D + H$ with $H = \rec(K)$ be as above.

\begin{lemma}\label{lem:bounded-successors}
Assuming $K$ is non-empty, it has bounded successors if and only if $H$ has bounded successors.
\end{lemma}

\begin{proof}
Choose any $x$ with $K(x) \ne \varnothing$.
We have that
\[
  \rec(K(x)) = \{v \colon B v \ge 0\} = H(0).
\]
By the Minkowski--Weyl decomposition, a non-empty polyhedron is bounded if and only if its recession cone is $\{0\}$.
Hence $K$ has bounded successors if and only if $H(0) = \{0\}$.
For every $u$ with $H(u) \ne \varnothing$, the same calculation gives $\rec(H(u)) = H(0)$.
Thus $H$ has bounded successors under exactly the same condition.
\end{proof}

For closed cone relations, bounded successors imply a bound on the growth of runs.

\begin{lemma}\label{lem:cone-successor-bound}
A closed cone relation $V$ has bounded successors if and only if there exists $L \ge 1$ such that
\[
  \norm{x'} \le L \norm{x}
\]
for all $(x, x') \in V$.
\end{lemma}

\begin{proof}
The bound implies that each successor set is bounded.
Conversely, suppose that $V$ has bounded successors but no such bound exists.
Choose $(u_n, v_n) \in V$ with $\norm{v_n} > n \norm{u_n}$ for every $n \ge 1$.
Since $V$ is a cone,
\[
  \biggl(\frac{u_n}{\norm{v_n}}, \frac{v_n}{\norm{v_n}}\biggr) \in V.
\]
After passing to a subsequence, these pairs converge to $(0, v)$ with $\norm{v} = 1$.
Closedness gives $(0, v) \in V$.
Since $V$ is a cone, $V(0)$ contains all non-negative multiples of $v$, contradicting boundedness of $V(0)$.
\end{proof}

For a non-empty $K$ with bounded successors, the preceding two lemmas give $L_0 \ge 1$ such that $\norm{x'} \le L_0 \norm{x}$ for all $(x, x') \in H$.
From the Minkowski--Weyl decomposition it then follows that for all $(x, x') \in K$,
\[
  1 + \norm{x'} \le L (1 + \norm{x})
\]
for a fixed $L \ge 1$.

\begin{lemma}\label{lem:closed-viability}
For a closed cone relation $V$ with bounded successors we have that $W \coloneqq \mathcal{D}_\infty(V)$ is a closed cone.
\end{lemma}

\begin{proof}
Because $V$ is a cone, the runs in $V$ are closed under taking non-negative linear combinations.
Hence $W$ is a cone.
Take $\seq{z_n}$ in $W$ such that $z_n \to z$.
By definition of $W$, there exists $\seq{y_n}$ in $W$ such that $(z_n, y_n) \in V$ for all $n$.
From \Cref{lem:cone-successor-bound} and the Bolzano-Weierstrass theorem it follows that for a subsequence of $\seq{(z_n,y_n)}$ we have that $y_n \to y$ for some $y$.
Because $V$ is closed, it follows that $(z, y) \in V$.
Observing that $y$ still lies in the closure of $W$, we repeat this process \emph{ad infinitum} to construct an infinite $V$-run starting at $z$.
\end{proof}

\section{Eigenvalues of cone relations}\label{sec:eigenvalues}

Suppose that we wish to make every infinite run of a loop sub-exponential by dividing its $n$th state by $\rho^n$.
How small can we take $\rho$?
We first consider this question for cone relations.

\subsection{Growth of runs in a cone}

For a cone relation $V$ and $\rho > 0$, define
\[
  V / \rho = \{(x, x') \colon (x, \rho x') \in V\}.
\]
A sequence $\seq{x_n}$ is a run in $V$ if and only if $\seq{\rho^{-n} x_n}$ is a run in $V / \rho$.
An \emph{eigenvalue} of $V$ is a number $\rho \ge 0$ for which $(v, \rho v) \in V$ for some $v \ne 0$.
Such a pair gives the run $(v, \rho v, \rho^2 v, \ldots)$.
Write $\Lambda(V)$ for the set of eigenvalues of $V$.
When $\Lambda(V)$ is non-empty and bounded, let
\[
  \sigma(V) = \sup \Lambda(V).
\]
The set $\Lambda(V)$ need not be finite.
For example, the scalar relation given by $x \ge 0$ and $x \le x' \le 2 x$ has $\Lambda(V) = [1, 2]$.

The recession cones of $K_+$ and $K_-$ in~\eqref{eq:two-loops} have exactly the same eigenvectors and eigenvalues.
Indeed, an eigenvector $(x, y)$ with eigenvalue $\rho$ satisfies
\[
    (\rho - 2) x = 0, \qquad (\rho - 2) y = \pm x .
\]
Thus $\rho = 2$, $x = 0$ and $y > 0$.
In particular, no eigenvector has strictly positive first coordinate, even in the case of $K_+$.

For the rest of this subsection, assume that $V$ is closed and has bounded successors, and that $W = \mathcal{D}_\infty(V)$ is non-zero and pointed.
We return to the remaining cases in \Cref{sec:degenerate}.
By \Cref{lem:closed-viability}, $W$ is also closed.

\begin{lemma}\label{lem:eigenvalue-existence}
The set $\Lambda(V)$ is non-empty and compact.
In particular,
\[
  \sigma(V) = \sup \Lambda(V) = \max \Lambda(V) < \infty.
\]
\end{lemma}

\begin{proof}
By \Cref{lem:cone-successor-bound}, all eigenvalues are bounded by the same constant $L$.
Take a sequence $\seq{\rho_n}$ in $\Lambda(V)$ with $\rho_n \to \rho$, and choose corresponding eigenvectors $v_n$ of norm one.
After passing to a subsequence, $v_n \to v$ with $\norm{v} = 1$.
Closedness of $V$ gives $(v, \rho v) \in V$, so $\rho \in \Lambda(V)$.
Hence $\Lambda(V)$ is closed.

The cone $W$ is recurrent for $V$ by definition.
By the pointedness assumption, there exists a linear functional $g \colon \R^d \to \R$ that is strictly positive on $W \setminus \{0\}$.
Then
\[
  B_0 = \{x \in W \colon g(x) = 1\}
\]
is a non-empty compact convex base of $W$.
If $(x, 0) \in V$ for some $x \in B_0$, then $0 \in \Lambda(V)$, and the conclusion follows from compactness.
Suppose otherwise.

By \Cref{lem:cone-successor-bound}, the set
\[
  \Gamma = \{(x, x') \in V \colon x \in B_0,\ x' \in W\}
\]
is compact.
Our assumption gives $g(x') > 0$ on $\Gamma$, so these values are bounded away from zero.
For $x \in B_0$, let
\[
  F(x) = \{x' / g(x') \colon x' \in W,\ (x, x') \in V\}.
\]
These sets are non-empty because $W$ is recurrent for $V$.
They lie in $B_0$, and the continuous image of $\Gamma$ under $(x, x') \mapsto (x, x' / g(x'))$ is the graph of $F$.
Thus $F$ has a closed graph and compact values.
Its values are also convex.
Indeed, for successors $y_1, y_2 \in W$ of $x$ and $\theta \in [0, 1]$, normalising their convex combination with weights proportional to $\theta / g(y_1)$ and $(1 - \theta) / g(y_2)$ gives $\theta y_1 / g(y_1) + (1 - \theta) y_2 / g(y_2)$.
Kakutani's fixed-point theorem gives $x \in B_0$ with $x \in F(x)$.
Hence $(x, \rho x) \in V$ for some $\rho > 0$, so $\Lambda(V)$ is non-empty.
Compactness now gives the claimed maximum.
\end{proof}

For a relation $R$, write $\Delta(R) = \{x' - x \colon (x, x') \in R\}$.

\begin{theorem}\label{thm:cone-growth}
Suppose that $V$ is polyhedral and $\rho > \sigma(V)$.
There exists a linear functional~$g$, strictly positive on $W \setminus \{0\}$, such that every $(x, x') \in V$ satisfies
\[
  g(x') \le \rho g(x).
\]
Consequently, every infinite run $\seq{x_n}$ in $V$ satisfies $\norm{x_n} = O(\rho^n)$.
\end{theorem}

\begin{proof}
Write $S = V / \rho$.
Scaling the $n$th state of a run in $V$ by $\rho^{-n}$ gives a run in $S$ and leaves the initial state unchanged, so
\[
  \mathcal{D}_\infty(S) = W.
\]
Every eigenvalue of $S$ is less than $1$, since an eigenvalue $r \ge 1$ would give the eigenvalue $\rho r > \sigma(V)$ of $V$.

The cone $\Delta(S)$ is closed because it is polyhedral.
We first prove that
\begin{equation}\label{eq:increment-intersection}
  W \cap \Delta(V / \rho) = \{0\}.
\end{equation}

Suppose that $C = W \cap \Delta(S)$ is non-zero.
It is a closed pointed cone.
Given $x \in C$, choose an $S$-successor $x' \in W$.
Both $x$ and $x' - x$ lie in $\Delta(S)$, so their sum $x'$ also lies in $\Delta(S)$.
Hence $C$ is recurrent for $S$.
The restricted relation $S_C = S \cap (C \times C)$ is a closed cone relation with bounded successors and $\mathcal{D}_\infty(S_C) = C$.
Applying \Cref{lem:eigenvalue-existence} to $S_C$ gives $v \in C \setminus \{0\}$ and $r \ge 0$ with $(v, r v) \in S_C \subseteq S$.
Since every eigenvalue of $S$ is less than $1$, we have $r < 1$.
Choose $(u, u + v) \in S$, using $v \in \Delta(S)$, and let $z = u + v / (1 - r)$.
Adding transitions gives
\[
  (z, z) = (u, u + v) + \frac{1}{1 - r} (v, r v) \in S.
\]
If $z = 0$, then $(1 - r)(u, u + v) = (-v, -r v) \in S$, so $-v \in W$.
This contradicts pointedness of $W$, since $v \in W \setminus \{0\}$.
Therefore $z \ne 0$, and $(z, z)$ gives the eigenvalue $1$ of $S$, again a contradiction.
This proves~\eqref{eq:increment-intersection}.

Choose a compact convex base $B_0$ of $W$.
By~\eqref{eq:increment-intersection}, this base is disjoint from the closed cone $\Delta(S)$.
Strict separation gives a linear functional $g$ for which $\sup_{\Delta(S)} g < \inf_{B_0} g$.
The supremum is finite and $\Delta(S)$ is a cone containing zero, so this supremum equals zero.
Thus $g$ is strictly positive on $W \setminus \{0\}$ and non-positive on $\Delta(S)$.
For every $(x, x') \in V$, we have $x' / \rho - x \in \Delta(S)$, giving $g(x') \le \rho g(x)$.

Compactness of the intersection of $W$ with the unit sphere gives $\delta > 0$ such that $g(x) \ge \delta \norm{x}$ for every $x \in W$.
Every state of an infinite $V$-run $\seq{x_n}$ belongs to $W$.
Hence
\[
  \delta \norm{x_n} \le g(x_n) \le \rho^n g(x_0).
  \qedhere
\]
\end{proof}

The strict inequality $\rho > \sigma(V)$ is necessary in the growth bound.
For example, on the non-negative quadrant, the update $(x_1, x_2) \mapsto (x_1, x_2 + x_1)$ has $\sigma(V) = 1$, but its run $\seq{(1, n)}$ is unbounded.

\subsection{Growth of runs in general \texorpdfstring{$K$}{K}}

In this subsection, let $K = D + H$ be a non-empty linear constraint loop with bounded successors, where $D$ is compact and $H = \rec(K)$.
Assume that $W = \mathcal{D}_\infty(H)$ is non-zero and pointed.
By \Cref{lem:bounded-successors,lem:closed-viability}, $H$ has bounded successors and $W$ is closed.
Define $\sigma = \sigma(K)$ as $\sigma(H)$, which exists and is finite by \Cref{lem:eigenvalue-existence}.

\begin{theorem}\label{thm:affine-growth}
Every infinite run $\seq{x_n}$ in $K$ satisfies $\norm{x_n} = O(1 + \rho^n)$ for every $\rho > \sigma$, where the implied constant depends on $K$, $\rho$, and $x_0$.
\end{theorem}

We will need the following lemma.

\begin{lemma}\label{lem:asymptotic-directions}
If $\seq{x_n}$ is a sequence in $\mathcal{D}_\infty(K)$ such that $\norm{x_n} \to \infty$ and $x_n / \norm{x_n} \to v$, then $v \in W$.
\end{lemma}

\begin{proof}
For each $n$, choose an infinite $K$-run $x_{n,0}, x_{n,1}, \ldots$ with $x_{n,0} = x_n$.
The affine bound following \Cref{lem:cone-successor-bound} gives $L \ge 1$ such that, for every $n$ and $j \ge 0$,
\[
  1 + \norm{x_{n,j}} \le L^j (1 + \norm{x_n}).
\]
Hence $x_{n,j} / \norm{x_n}$ is bounded as $n \to \infty$ for each fixed $j$.
By successively taking subsequences and then taking a diagonal subsequence, we obtain limits $v_j$ at every depth $j$, with $v_0 = v$.
Dividing $A x_{n,j} + B x_{n,j + 1} \ge c$ by $\norm{x_n}$ and passing to the limit gives $A v_j + B v_{j + 1} \ge 0$.
Thus $v_0, v_1, \ldots$ is an infinite $H$-run, and $v \in W$.
\end{proof}

\begin{proof}[Proof of \Cref{thm:affine-growth}]
Fix $\rho > \sigma$ and choose $b$ with $\sigma < b < \rho$ and $b \ne 1$.
By \Cref{thm:cone-growth}, there exists a linear functional $g$, strictly positive on $W \setminus \{0\}$, such that
\[
  g(x') \le b g(x)
\]
for every $(x, x') \in H$.
The intersection of $W$ with the unit sphere is compact, so $g$ has a positive minimum $\delta$ there.
By \Cref{lem:asymptotic-directions}, $g(x) \ge (\delta / 2) \norm{x}$ for every $x \in \mathcal{D}_\infty(K)$ of sufficiently large norm.
Otherwise a normalised subsequence would converge to a unit vector in $W$ at which $g \le \delta / 2$.
Taking $M = 2 / \delta$ and bounding $\norm{x} - M g(x)$ on the remaining ball gives $\beta \ge 0$ such that, for every $x \in \mathcal{D}_\infty(K)$,
\begin{equation}\label{eq:affine-functional-bound}
  \norm{x} \le M g(x) + \beta.
\end{equation}

Since $D$ is compact, we can choose $c_0 \ge 0$ such that $g(x') - b g(x) \le c_0$ for every $(x, x') \in D$.
Adding the contributions from $D$ and $H$ shows that every infinite $K$-run $\seq{x_n}$ satisfies
\[
  g(x_{n + 1}) \le b g(x_n) + c_0.
\]
Iterating this inequality and applying \eqref{eq:affine-functional-bound} gives
\[
  \norm{x_n} \le M b^n |g(x_0)| + M c_0 \sum_{j = 0}^{n - 1} b^j + \beta.
\]
Since $b \ne 1$, the geometric sum is $O(1 + b^n)$.
The inequality $b < \rho$ therefore gives $\norm{x_n} = O(1 + \rho^n)$, as required.
\end{proof}

Suppose $\sigma > 1$.
We see that dividing the $n$th state by $\sigma^n$ makes every infinite run of $K$ or $H$ sub-exponential.
Indeed, for any $r > 1$ apply the growth bounds with $\rho = \sigma r$.
For $H$ this choice of scaling factor is best possible, since $H$ admits a run $\seq{\sigma^n v}$ with $v \ne 0$.

\section{Sub-exponential runs}\label{sec:subexponential}

Write a regular sequence $\seq{x_n}$ in the form~\eqref{eq:regular-definition}, combining terms with equal $\mu_j$ and discarding zero polynomial factors.
The remaining $\mu_j$ are the \emph{rates} of $\seq{x_n}$.
The empty sum represents the zero sequence.
The \emph{degree} $\deg(p)$ of a vector-valued polynomial $p$ is the largest degree of its coordinate polynomials, with $\deg(0) = -\infty$.
The \emph{order} of $\seq{x_n}$ is $\sum_{j = 1}^s (\deg(p_j) + 1)$, with order $0$ for the zero sequence.
This is the least order of a homogeneous linear recurrence with real constant coefficients satisfied by all its coordinates.

A run $\seq{x_n}$ is \emph{polynomial} if $x_n = p(n)$ for a vector-valued polynomial $p$.
Its degree is $\deg(p)$.
A non-zero polynomial run has the single rate $1$.
A run $\seq{x_n}$ is \emph{sub-exponential} if $\norm{x_n} = O(r^n)$ for every $r > 1$.
A regular run is sub-exponential if and only if all its rates are at most $1$.

\subsection{A linear programme for polynomial runs}

Fix a linear constraint loop $K = \{(x, x') \colon A x + B x' \ge c\}$ in dimension $d$, where $A, B \in \R^{k \times d}$ and $c \in \R^k$, and write $H = \rec(K)$.
We prove \Cref{thm:sub-exponential} by giving an explicit test for a polynomial run.
The case $d = 0$ is immediate, so assume $d \ge 1$.
Let $C = A + B$ and consider the following system in $a_0, \ldots, a_d \in \R^d$, imposing the middle inequality for $1 \le i < d$.
\begin{equation}\label{eq:polynomial-lp}
  C a_0 + B a_1 \ge c, \qquad C a_i + B a_{i + 1} \ge 0, \qquad C a_d \ge 0 .
\end{equation}
We use the convention $a_{d + 1} = 0$.
The system has $d(d + 1)$ scalar variables in total.
Intuitively, $a_i$ is the initial value of the $i$-th difference sequence of the polynomial run.
(The difference sequence of $\seq{x_n}$ is $\seq{x_{n+1}-x_n}$, and the $i$-th difference is the $i$-fold application of this transformation.)
A solution of~\eqref{eq:polynomial-lp} yields a polynomial run in $K$ whose first $d$ successive difference sequences are runs in $H$.

\begin{theorem}\label{thm:polynomial-gap}
The following are equivalent.
\begin{enumerate}
  \item $K$ has a sub-exponential run.
  \item $K$ has a polynomial run of degree at most $d$.
  \item The system~\eqref{eq:polynomial-lp} is feasible.
\end{enumerate}
\end{theorem}

Intuitively, when \eqref{eq:polynomial-lp} is infeasible, we can construct linear functionals $f_0, \ldots, f_d \colon \R^d \to \R$ such that $f_i(x_n)$ grows at least as a degree-$(i + 1)$ polynomial along every infinite $K$-run.
A linear dependence among these functionals then forces a sum of their values, and hence the run itself, to grow exponentially.

\begin{proof}
Suppose that~\eqref{eq:polynomial-lp} is feasible, and let $a_0, \ldots, a_d$ be a solution.
The first inequality gives $(a_0, a_0 + a_1) \in K$, so $K$ is non-empty and hence $H = \{(x, x') \colon A x + B x' \ge 0\}$.
Set $g_n^{(d + 1)} = 0$ for every $n$.
For each $i$ with $0 \le i \le d$, define a sequence recursively by
\[
  g_0^{(i)} = a_i, \qquad g_{n + 1}^{(i)} = g_n^{(i)} + g_n^{(i + 1)}.
\]
Thus the increments of $\seq{g_n^{(i)}}$ form the sequence $\seq{g_n^{(i + 1)}}$.
Induction gives $g_n^{(i)} = \sum_{j = i}^{d} \binom{n}{j - i} a_j$.
Consequently,
\[
  A g_n^{(i)} + B g_{n + 1}^{(i)}
    = \sum_{j = i}^{d} \binom{n}{j - i} (C a_j + B a_{j + 1}).
\]
For $i \ge 1$, every term on the right is non-negative, so $\seq{g_n^{(i)}}$ is an $H$-run.
For $i = 0$, the first term is at least $c$ and all other terms are non-negative, so
\begin{equation}\label{eq:polynomial-run}
  z_n = g_n^{(0)} = \sum_{i = 0}^d \binom{n}{i} a_i
\end{equation}
is a polynomial $K$-run of degree at most $d$, and hence is sub-exponential.

We show that infeasibility rules out a sub-exponential run.
Write~\eqref{eq:polynomial-lp} as
\begin{gather}
  \begin{bmatrix}
    C & B & & \\
      & C & \ddots & \\
      &   & \ddots & B \\
      &   &        & C
  \end{bmatrix}
  \begin{bmatrix}
    a_0 \\ a_1 \\ \vdots \\ a_d
  \end{bmatrix}
  \ge
  \begin{bmatrix}
    c \\ 0 \\ \vdots \\ 0
  \end{bmatrix}.
\label{eq:constraint-matrix}
\end{gather}
If this system of constraints is infeasible, Farkas's lemma gives $\lambda \ge 0$ such that $\lambda^\top M = 0$ and $\lambda^\top \cdot (c, 0, \ldots, 0) > 0$, where $M$ is the displayed matrix in~\eqref{eq:constraint-matrix}.
Write $\lambda^\top$ in row blocks $\lambda_0, \ldots, \lambda_d$ of length $k$.
The first block column and the right-hand side give
\[
  \lambda_0 C = 0, \qquad \lambda_0 c > 0.
\]
For each $i$ with $1 \le i \le d$, the remaining block columns give
\[
  \lambda_{i - 1} B + \lambda_i C = 0.
\]
For $0 \le i \le d$, define the linear functional $f_i$ and the constant $t_i$ by
\[
  f_i(x) = \lambda_i B x, \qquad t_i = \lambda_i c.
\]
For every transition $(x, x') \in K$, we have
\[
  f_0(x') - f_0(x)
    = \lambda_0 B \cdot (x' - x)
    \ge \lambda_0 \cdot (c - C x)
    = t_0 > 0.
\]
For each $i$ with $1 \le i \le d$, the same calculation gives
\[
  f_i(x') - f_i(x)
    \ge t_i - \lambda_i C x
    = f_{i - 1}(x) + t_i.
\]
If $f_0 = 0$, the first inequality rules out every transition, so $K$ is empty and has no sub-exponential run.
Take an infinite run $\seq{x_n}$ in $K$ and let $h_i(n) = f_i(x_n)$.
The first transition inequality gives $h_0(n) \ge h_0(0) + n t_0$, so $h_0(n) \to +\infty$.
Inductively, if $h_{i - 1}(n) \to +\infty$, then $h_i(n + 1) - h_i(n) \ge 1$ for all sufficiently large $n$, and hence $h_i(n) \to +\infty$.
Since the $d + 1$ linear functionals are linearly dependent, choose the least $j$ such that $f_j$ is a linear combination of $f_0, \ldots, f_{j - 1}$.
Write $S_n = \sum_{i = 0}^j h_i(n)$.
By the dependence and eventual positivity, there exists $C_0 > 0$ such that, for all sufficiently large $n$,
\[
   0 < S_n \le C_0 \sum_{i = 0}^{j - 1} h_i(n) .
\]
Adding the transition inequalities now gives, for all sufficiently large $n$,
\[
   S_{n + 1} - S_n \ge \sum_{i = 0}^{j - 1} h_i(n) + \sum_{i = 0}^j t_i
       \ge \frac{S_n}{2 C_0} .
\]
Thus $S_n$ grows at least exponentially.
Since $S_n$ is a fixed linear functional of $x_n$, this rules out a sub-exponential run.
\end{proof}

For real algebraic input we can solve~\eqref{eq:polynomial-lp} effectively.
In particular, under the hypotheses of \Cref{thm:affine-growth}, if $\sigma \le 1$ then every infinite $K$-run is sub-exponential and this test decides termination.

\subsection{Scaling by the largest eigenvalue}\label{sec:scaling}

Let us return to the case $\sigma > 1$ of \Cref{sec:eigenvalues}.
On writing $x_n = \sigma^n z_n$, the condition for $\seq{x_n}$ to be a $K$-run becomes
\[
    A z_n + \sigma B z_{n + 1} \ge \sigma^{-n} c .
\]
If the right-hand side were zero, we could apply \Cref{thm:polynomial-gap}.
Suppose a run of the homogeneous loop has slack at least one in some row at every step.
On scaling up, the slack in $H$ will be at least $\sigma^n$.
This will eventually suffice for the corresponding affine constraint, even if we subsequently add any sequence of order $o(\sigma^n)$.

We only assume in what follows that $K$ is non-empty, that $\sigma > 1$ is the largest eigenvalue of $H$ and that every infinite run of $S = H/\sigma$ is sub-exponential.
For which rows $i$ does there exist an $H$-run with slack at least $\sigma^n$ in row $i$ at every step $n$?
Dividing the $n$th state by $\sigma^n$, we see that this amounts to asking whether the loop
\begin{equation}\label{eq:scaled-test}
      A z + \sigma B z' \ge e_i
\end{equation}
has an infinite run, where $e_i$ is the $i$th unit column.
Every such run is a run of $S$ and hence sub-exponential.
Thus \Cref{thm:polynomial-gap} answers our question by linear programming and, in the affirmative case, supplies a polynomial run of~\eqref{eq:scaled-test}.

Let $I$ consist of the rows for which the answer is negative.
These are precisely the rows tight throughout every polynomial $S$-run.
Indeed, if the slack in a row is a non-zero polynomial, it is bounded below by a positive constant on a tail.
Taking this tail and multiplying by a sufficiently large constant gives a run of~\eqref{eq:scaled-test}.

Adding a polynomial run of~\eqref{eq:scaled-test} for each $i$ outside $I$ gives a single polynomial $S$-run $\seq{z_n}$ with slack at least one in all these rows.
If every row belongs to $I$, take the zero run.
On scaling up we obtain an $H$-run
\begin{equation}\label{eq:retained-rows}
    q_n = \sigma^n z_n
\end{equation}
with zero slack on $I$ and slack at least $\sigma^n$ in each remaining row at step $n$.

For example, after scaling down the recession cones of~\eqref{eq:two-loops} by $2$, we obtain $u' = u$, $v' = v \pm u/2$ on the non-negative quadrant.
For $K_+$ the polynomial run $\seq{(1, 1 + n/2)}$ gives slack at least one in both guard inequalities.
Only the equations remain tight.
For $K_-$ we must have $u = 0$ on any infinite run, since otherwise $v$ eventually becomes negative.
Here $I$ contains the first guard inequality as well as the equations.

It remains to satisfy the affine constraints on $I$.
To this end we shall construct a second sequence which we can add to $\seq{q_n}$.
How do we obtain a problem of smaller dimension?

\section{The quotient construction}\label{sec:quotient-construction}

We now describe our main tool for dimension reduction.
Let
\[
K = \{(x, x') \colon A x + B x' \ge c\} \subseteq \R^{2d}
\]
be a linear constraint loop and $E \subseteq \R^d$ be a subspace.
Write $d' = \dim(E)$ and $\pi \colon \R^d \to E^\perp$ for the orthogonal projection, and identify $E^\perp$ with $\R^{d - d'}$ using an orthonormal basis.
Two states have the same projection exactly when their difference belongs to $E$.
Define the \emph{quotient loop} by
\[
  K / E = \{(\pi(x), \pi(x')) \colon (x, x') \in K\} \subseteq \R^{2(d - d')}.
\]
This is again a polyhedron.
Write $K = D + H$ as in~\eqref{eq:mw}.
Projection gives
\[
  K / E = D / E + H / E, \qquad \rec(K / E) = H / E.
\]
The first identity follows from linearity.
For non-empty $K$, the second follows because $D / E$ is compact and $H / E$ is a polyhedral cone.
For empty $K$, both sides equal $\R^{2(d - d')}$.

Every $K$-run $\seq{x_n}$ projects to a $(K / E)$-run $\seq{\pi(x_n)}$, so non-termination passes to the quotient.
The converse, however, need not hold.
For a quotient run $\seq{u_n}$, we can choose a representative transition $(r_n, s_n) \in K$ for each $(u_n, u_{n + 1})$, but we know only that $s_n - r_{n + 1} \in E$.
These representatives need not form a run.
For a regular quotient run, the first step is to choose the representatives regularly.

\begin{lemma}\label{lem:regular-representatives}
Let $\seq{u_n}$ be a regular $(K / E)$-run.
We can construct a linear transformation $L \colon \R^{2(d - d')} \to \R^{2d}$ and a vector $b \in \R^{2d}$ such that the regular sequences $\seq{r_n}$ and $\seq{s_n}$ defined by
\begin{equation}\label{eq:affine-transition-representatives}
  (r_n, s_n) = L(u_n, u_{n + 1}) + b
\end{equation}
satisfy
\[
  (r_n, s_n) \in K, \qquad \pi(r_n) = u_n, \qquad \pi(s_n) = u_{n + 1}
\]
for all sufficiently large $n$.
\end{lemma}

\begin{proof}
A single transition $(x, x') \in K / E$ can be lifted using one of finitely many affine choices
\[
  (r, s) = L_j(x, x') + b_j.
\]
Each choice is valid on a polyhedron $P_j \subseteq K / E$, where $(r, s) \in K$, $\pi(r) = x$, and $\pi(s) = x'$.
Indeed, eliminate the missing coordinates by Fourier--Motzkin elimination and restore them in reverse order, choosing the greatest lower bound if one exists, the least upper bound otherwise, and zero if neither exists.
The polyhedra $P_j$ cover $K / E$.
By regularity, each affine inequality defining some $P_j$ eventually either always holds or does not hold on the transition $(u_n, u_{n + 1})$.
Hence there exists a single $P_j$ containing all but finitely many transitions of $\seq{u_n}$.
\end{proof}

In our applications we can discard some inequalities without changing the quotient so that $E$ is recurrent for the equality relation of the remaining inequalities.
We first consider the case in which all inequalities are retained, i.e., $E$ is recurrent for the linear relation
\[
  \{(x, x') \colon A x + B x' = 0\}.
\]
Choose a basis of $E$ and successors in $E$ of the basis elements and extend linearly to obtain a linear transformation $T \colon E \to E$ satisfying $A e + B T(e) = 0$ for every $e \in E$.
Adding $(e, T(e))$ to a transition of $K$ therefore preserves the slack of all constraints.

Let $(r_n, s_n)$ be regular representative transitions of a tail of a quotient run.
The sequence of their \emph{joining errors} $\delta_n \coloneqq s_n - r_{n + 1} \in E$ is regular and has rates among those of the quotient run and, possibly, one.
We correct the errors $\delta_n$ by adding $(e_n, T(e_n))$ to the $n$th transition, where $e_n \in E$.
The corrected transitions $(r_n + e_n, s_n + T(e_n))$ join precisely when
\[
  e_{n + 1} = T(e_n) + \delta_n.
\]
The following lemma ensures that we can choose regular corrections without introducing rates beyond those of $\seq{\delta_n}$.

\begin{lemma}\label{lem:forced-recurrence}
Let $E \subseteq \R^d$ be a subspace, $T \colon E \to E$ be a linear map, and $\seq{\delta_n}$ be a regular sequence in $E$.
There exists an initial value $e_0 \in E$ such that the recurrence
\begin{equation}\label{eq:forced-recurrence}
  e_{n + 1} = T(e_n) + \delta_n
\end{equation}
defines a regular sequence with the same rates as $\seq{\delta_n}$.
\end{lemma}

\begin{proof}
By linearity, it suffices to consider $\delta_n = \rho^n p(n)$ for an $E$-valued polynomial $p$ and $\rho > 0$.
We seek $e_n = \rho^n q(n)$, where $q$ is a polynomial satisfying
\[
  \rho q(n + 1) - T(q(n)) = p(n).
\]
If $p = 0$, take $q = 0$.

We solve this equation by induction on $\dim(E)$.
If $\rho\,\mathrm{Id} - T$ is invertible, we can determine the coefficients of $q$ from the highest degree down.
Indeed, at each degree the unknown coefficient is multiplied by $\rho\,\mathrm{Id} - T$.

Otherwise choose $v \ne 0$ with $T(v) = \rho v$.
Since $T$ induces a map on the quotient of $E$ by $\Span(\{v\})$, we can solve the equation in this quotient by induction.
Lift the coefficients of the resulting polynomial arbitrarily to $E$, obtaining a polynomial $q_0$.
Then, for some scalar polynomial $b$,
\[
    p(n) - \rho q_0(n + 1) + T(q_0(n)) = b(n) v .
\]
It remains to correct the error in the direction of $v$.
Since partial sums of a polynomial are polynomial, the required solution is
\[
    q(n) = q_0(n) + \frac{v}{\rho} \sum_{j = 0}^{n - 1} b(j) . \qedhere
\]
\end{proof}

\begin{lemma}\label{thm:controlled-lifting}
Suppose there exists a linear transformation $T \colon E \to E$ with $A e + B T(e) = 0$ for all $e \in E$.
Then every regular $(K / E)$-run has a tail that lifts to a regular $K$-run whose rates are among those of the quotient run and possibly $1$.
\end{lemma}

\begin{proof}
Applying \Cref{lem:regular-representatives}, choose regular representatives $(r_n, s_n)$ of a tail of the quotient run.
Their rates, and hence those of $\delta_n = s_n - r_{n + 1}$, are among the quotient rates and possibly~$1$.
Applying \Cref{lem:forced-recurrence}, choose regular corrections $\seq{e_n}$ in $E$ satisfying $e_{n + 1} = T(e_n) + \delta_n$ with the same rates as $\seq{\delta_n}$.
Then $(r_n + e_n, s_n + T(e_n))$ are the transitions of the required lift.
\end{proof}

\section{The case of \texorpdfstring{$1 < \sigma < \infty$}{1 < sigma < infinity}}\label{sec:critical}

We return to the setting of \Cref{sec:scaling}.
Recall that $I$ consists of the rows tight on every polynomial run of $S = H/\sigma$.
Write $K_I$ for the loop given by $A_I x + B_I x' \ge c_I$.
If we can construct a regular $K_I$-run with rates in $[1, \sigma)$, we can add it to the $H$-run~\eqref{eq:retained-rows} without affecting the slacks on $I$.

\subsection{Lifting a slower run}

Which subspace shall we quotient out?
We want to be able to correct the joining errors of \Cref{sec:quotient-construction} without changing the slacks on $I$.
We therefore take
\begin{equation}\label{eq:critical-subspace}
   E = \mathcal{D}_\infty(\{(x, x') \colon A_I x + B_I x' = 0\}).
\end{equation}
Every $q_n$ belongs to $E$ by construction.
Moreover, choose $v \ne 0$ with $(v, \sigma v) \in H$.
The constant sequence with value $v$ is a polynomial $S$-run.
Hence $A_I v + \sigma B_I v = 0$, so $\seq{\sigma^n v}$ witnesses $v \in E$.
Thus $P = K/E$ has smaller dimension.

Observe that $P = K_I/E$.
Indeed, adding a sufficiently large non-negative multiple of $(q_0, q_1)$ to any transition of $K_I$ gives a transition of $K$ with the same projection.

\begin{lemma}\label{lem:slower-lift}
A tail of any regular $P$-run with rates in $[1, \sigma)$ lifts to a regular $K$-run with rates in $[1, \sigma]$.
\end{lemma}

\begin{proof}
By \Cref{lem:linear-domain}, $E$ admits a linear successor for the equations in~\eqref{eq:critical-subspace}.
Thus \Cref{thm:controlled-lifting} gives a lift $\seq{\widetilde u_n}$ of a tail to $K_I$, introducing only the rate $1$, if any.
In particular $\widetilde u_n = o(\sigma^n)$.
Adding $\seq{q_n}$ leaves all slacks on $I$ unchanged and contributes at least $\sigma^n$ to the remaining rows.
Hence a tail of $\seq{\widetilde u_n + q_n}$ is a regular $K$-run with the required projection and rates.
\end{proof}

In $K_+$ the equations in~\eqref{eq:critical-subspace} simply prescribe the update.
We have $E = \R^2$ and the quotient has dimension zero.
In $K_-$ we have in addition the equation $x = 0$, so $E$ is the $y$-axis.
The quotient is
\[
     P = \{(x, x') \colon x \ge 1, \ x' = 2 x\}.
\]
It has a regular run, but none with rates in $[1, 2)$.
Indeed, lifting the run $\seq{2^n}$ to $K_I$ gives $y_n = 2^n(y_0 - n/2)$.
No matter how large we take $y_0$, we cannot satisfy the omitted guard inequality $y \ge 0$ indefinitely.

\subsection{The auxiliary loop}\label{sec:auxiliary-loop}

How do we ensure that the rates of the quotient run are strictly less than $\sigma$?
The following construction applies to any linear constraint loop $P$ and any $\sigma > 1$.

Consider a step from $u$ to $r u$, where $r \ge 1$.
If we start instead at the point $(1 - t)u + t r u$ between the two endpoints, the target is $r/(1 - t + t r)$ times the new source.
For $0 < t < 1$ this factor tends to $1/t$ as $r$ tends to infinity.
We therefore take $t = 1/\sigma$ and consider the auxiliary loop
\begin{equation}\label{eq:discount}
  \widehat P_\sigma = \biggl\{(u, v) \colon \biggl(\frac{(\sigma - 1) u + v}{\sigma}, v\biggr) \in P\biggr\}.
\end{equation}
Thus for an auxiliary transition $(u, v)$ the point $a = (1 - 1/\sigma)u + (1/\sigma)v$ lies between $u$ and $v$, and $(a, v)$ is a $P$-transition.
Equivalently, we extend each transition backwards while keeping its target fixed, so that the final fraction $(\sigma-1)/\sigma$ of the auxiliary step is a transition of $P$.
The transitions of $P$ obtained from successive auxiliary steps need not join.

Write
\[
    f_\sigma(r) = \frac{\sigma r}{\sigma-1+r}, \qquad f_\sigma(\infty) = \sigma .
\]
This function is strictly increasing on $[1,\infty]$ and fixes $1$.
We first show how to make the shortened transitions join.

\begin{lemma}\label{lem:convert-run}
A regular $\widehat P_\sigma$-run with rates at least $1$ gives a regular $P$-run with rates in $[1,\sigma)$.
\end{lemma}

\begin{proof}
Let $u = \seq{u_n}$ be a regular $\widehat P_\sigma$-run with rates at least $1$.
First consider a pure exponential run $u_n = \mu^n w$, where $\mu \ge 1$ and $w \ne 0$.
Its associated $P$-transitions are $\mu^n (a, \mu w)$, where
\[
  a = \frac{\sigma - 1 + \mu}{\sigma} w.
\]
In order for the transitions $r^n (a, \mu w)$ to join we require $r a = \mu w$, i.e., $r = f_\sigma(\mu)$.
Since $1 \le r \le \mu$, each such pair is a convex combination of the two $P$-transitions $(a, \mu w)$ and $\mu^n(a, \mu w)$.
Thus $\seq{r^n a}$ is a $P$-run of rate $r < \sigma$.

To extend this conversion to polynomial factors, write $b_0(n) = 1$ and, for each integer $j \ge 1$, define
\[
  b_j(n) = \frac{n (n + 1) \cdots (n + j - 1)}{j!}.
\]
Why use these polynomials?
We shall express the source of a transition in terms of two consecutive targets.
Write $\tau$ for the shift on sequences, i.e., $\tau(y)_n = y_{n + 1}$.
For the backward shift we have the particularly simple identity
\[
     b_j(n - 1) = b_j(n) - b_{j - 1}(n),
\]
where $b_{-1} = 0$.
Here we extend regular sequences to integer indices by their defining expressions.
The polynomials $b_j$ form a basis of the space of polynomials.
For each rate $\mu \ge 1$, let $r$ be as above and set $\delta = (\sigma - 1)/(\sigma - 1 + \mu)$.
Define $\Phi$ by
\[
  \Phi(\seq{b_j(n) \mu^n})_n = \delta^j b_j(n) r^n,
\]
and extend it linearly to regular sequences with rates at least $1$, and componentwise to vector sequences.
Thus we replace each rate and positively rescale the coefficients in this polynomial basis.
The transformation fixes constant sequences because $\mu = 1$ gives $r = 1$.

Moreover, $\Phi$ preserves eventual signs of scalar regular sequences.
A polynomial factor of degree $j$ and leading coefficient $\alpha \ne 0$ retains its degree, and its leading coefficient becomes $\alpha \delta^j$, which has the same sign.
After combining equal rates, the largest surviving rate determines the eventual sign.
Since $r$ is a strictly increasing function of $\mu$, the transformation preserves which term dominates.

Let $y_n = u_{n + 1}$ and $a_n = (1 - 1/\sigma)u_n + y_n/\sigma$.
Then $(a_n, y_n) \in P$.
If $x = \Phi(a)$, we need $x_{n + 1} = \Phi(y)_n$.
In other words we want
\begin{equation}\label{eq:backwards}
    \Phi\bigl((1 - 1/\sigma)\tau^{-1}(y) + y/\sigma\bigr) = \tau^{-1}(\Phi(y)).
\end{equation}
By linearity it suffices to check this for $y_n = \mu^n b_j(n)$.
Since
\[
    \frac{1}{r} = \frac{1 - 1/\sigma}{\mu} + \frac{1}{\sigma},
    \qquad
    \frac{\delta}{r} = \frac{1 - 1/\sigma}{\mu},
\]
both sides of~\eqref{eq:backwards} have $n$th term $\delta^j r^{n - 1}(b_j(n) - b_{j - 1}(n))$.
Thus the transformed transitions join.

Write $P = \{(x, x') \colon A x + B x' \ge c\}$ and let $h_n = A a_n + B y_n - c$.
The individual terms of a regular sequence need not give transitions of $P$.
We apply $\Phi$ to the entire slack in each row.
Since $\Phi$ is linear and fixes constants,
\[
  A x_n + B x_{n + 1} - c = \Phi(h)_n.
\]
Each coordinate of the right-hand side is eventually non-negative.
Taking a common sufficiently late tail therefore gives a regular $P$-run with all rates in $[1, \sigma)$.
\end{proof}

We are now in a position to apply induction on the dimension to $\widehat P_\sigma$.
If it gives us a regular run with rates at least $1$, then \Cref{lem:convert-run,lem:slower-lift} give us such a run of $K$.

What if the auxiliary loop terminates?
For $K_-$, substituting $x = (u + v)/2$ and $x' = v$ in the description of $P$ gives $u = 0$, $v \ge 2$.
No two such transitions can be made consecutively.
How can we use this fact to show that $K_-$ terminates, given that $P$ itself has an infinite run?

\section{Multiplier lists}\label{sec:lists}

Suppose for a moment that we knew how to produce a ranking function for any terminating loop of smaller dimension.
A ranking function for $P$ would give us one for $K$ by composition with the projection.
But the ranking function we obtain by induction is for $\widehat P_\sigma$.
We have just seen that we cannot in general turn it into one for $P$.

We shall ask for more from the induction hypothesis.
To see what form a certificate of termination might take, recall the proof of \Cref{thm:polynomial-gap}.
When the linear programme was infeasible, Farkas's lemma gave us non-negative rows $\lambda_0, \ldots, \lambda_d$ with $\lambda_0 c > 0$.
The resulting inequalities forced each $\lambda_i B x_n$ to tend to infinity along any infinite run.
If in addition we had $\lambda_d B = 0$, this would rule out \emph{every} infinite run.

How could we obtain the extra identity?
It would suffice to leave the last difference $a_{d + 1}$ free in~\eqref{eq:polynomial-lp} and still have an infeasible system.
We shall do this in \Cref{sec:finite-horizon}, allowing more differences and first changing the rate.
Let us see what happens to the identities when we change rates.

Write $\ell(x, x') = A x + B x'$.
For $1 \le r < \infty$ let $L_r(x) = \ell(x, r x)$, and let $L_\infty(x) = B x$.
For $1 \le a < b \le \infty$, a \emph{multiplier list} on $[a, b]$ consists of non-negative rows $\lambda_0, \ldots, \lambda_N$ of length $k$ satisfying the following identities of linear forms.
The middle identity is imposed for $1 \le j \le N$.
\begin{equation}\label{eq:list-identities}
   \lambda_0 L_a = 0, \qquad \lambda_j L_a + \lambda_{j - 1} L_b = 0, \qquad \lambda_N L_b = 0 .
\end{equation}
We allow $N = 0$.
We can always lengthen a list by appending zeros.
Write $\supp(\lambda)$ for the set of indices of the non-zero entries of a row $\lambda$.
The \emph{support} of a list is the union of the supports of its rows.

For $a = 1$ and $b = \infty$ these are precisely the identities we have just discussed.
Why associate an interval with such a list?
Writing $Q(t) = \sum_{j = 0}^N t^j\lambda_j$, we see that~\eqref{eq:list-identities} says precisely that
\begin{equation}\label{eq:list-polynomial}
       Q(t)(L_a + t L_b) = 0
\end{equation}
identically.
For finite $b$ and $t > 0$ we have
\[
       L_a + t L_b = (1 + t)L_{r(t)}, \qquad r(t) = \frac{a + b t}{1 + t} .
\]
For $b = \infty$ we have $L_a + t L_b = L_{a + t}$.
Thus for a non-zero list, as $t$ ranges over the positive reals we obtain a non-negative dependence among the rows of $L_r$ at each rate $a < r < b$.
Moreover, $Q(t)$ has the support of the whole list for every $t > 0$.
Consequently, if $K$ is non-empty and $(v, r v) \in H$ for such an $r$, all the rows in this support must be tight on $(v, r v)$.
At the left endpoint $Q(0) = \lambda_0$.

Consider a sequence of adjacent intervals with endpoints
\[
    1 = a_0 < a_1 < \cdots < a_l = \infty .
\]
Call a family consisting of one multiplier list on each interval \emph{compatible} if the first row $\lambda_0$ of the first list satisfies $\lambda_0 c > 0$ and the support of each list is contained in the support of the first row of the next list, whenever there is one.
In particular the first row of each list is non-zero.

We shall see in \Cref{sec:determinisation} how this inclusion of supports allows us to pass from one rate to the next in the construction of a ranking function.

\subsection{Changing the endpoints of the intervals}\label{sec:change-endpoints}

Let us return to the auxiliary loop of \Cref{sec:auxiliary-loop}.
Write $P$ as $A_P x + B_P x' \ge c_P$ and use the inequalities obtained by direct substitution in~\eqref{eq:discount} for $\widehat P_\sigma$.
Denote the corresponding maps by $L^P_r$ and $\widehat L_r$.
For finite $r$ let $\alpha_r = (\sigma-1+r)/\sigma$ and let $\alpha_\infty = 1/\sigma$.
Then for every $r \in [1,\infty]$ we have
\begin{equation}\label{eq:change-endpoints}
    \widehat L_r = \alpha_r L^P_{f_\sigma(r)} .
\end{equation}
Indeed, for finite $r$ we have $\widehat L_r(x) = \alpha_r A_P x + r B_P x$.
For $r = \infty$ the coefficient of $v$ in the auxiliary inequalities is $A_P/\sigma + B_P$.

Suppose now that we have a multiplier list $\lambda_0, \ldots, \lambda_N$ for $\widehat P_\sigma$ on $[a, b]$.
Substituting~\eqref{eq:change-endpoints} in~\eqref{eq:list-identities} shows that the rows
\[
    \widetilde\lambda_j = \biggl(\frac{\alpha_a}{\alpha_b}\biggr)^j \lambda_j
\]
form a multiplier list for $P$ on $[f_\sigma(a),f_\sigma(b)]$.
The first row is unchanged, as is the support of every row.
Since the right-hand side is still $c_P$, a compatible family for $\widehat P_\sigma$ gives lists for $P$ satisfying all the same conditions except that the last interval ends at $\sigma$.

It remains to lift these lists from $P$ to $K$ and to account for the interval $[\sigma, \infty]$.

\subsection{Lifting the lists}\label{sec:lift-lists}

\begin{lemma}\label{lem:lift-lists}
Suppose $K$ is non-empty and $K/E = K_I/E$, where $K_I$ is obtained by retaining just the inequalities indexed by $I$.
A compatible family for $K/E$ gives a compatible family for $K$ on the same intervals, supported on $I$.
The same holds if the lists cover only an initial interval $[1,b]$.
\end{lemma}

\begin{proof}
Write $P = K/E$ and choose any description $A_P u + B_P u' \ge c_P$ of $P$.
Each inequality holds on substituting $u = \pi(x)$ and $u' = \pi(x')$ for every $(x,x') \in K_I$.
By Farkas's lemma there exists a non-negative matrix $M$ with columns outside $I$ zero such that, identically,
\[
   A_P \pi(x) + B_P \pi(x') = M \ell(x,x'), \qquad M c \ge c_P .
\]
Hence $L^P_r(\pi(x)) = M L_r(x)$ for all $r$, including $\infty$.
Replace each row $\lambda_j$ by $\lambda_j M$.
This preserves~\eqref{eq:list-identities} and the strict inequality on the first row.
Since all entries are non-negative, the support of $\lambda_j M$ is the union of the supports of the rows of $M$ indexed by $\supp(\lambda_j)$.
Thus all required inclusions are preserved.
\end{proof}

Consider again $K_-$.
To specify multiplier rows, denote by $X, Y, U, V$ the unit rows selecting respectively the four left-hand sides
\[
      x, \qquad y, \qquad x' - 2 x, \qquad 2 y - y' - x .
\]
We write both equations as pairs of inequalities, but do not need the two opposite rows.
In the quotient $P$ we retain $X$ and the two inequalities for $x' = 2 x$.
In $\widehat P_2$ the left-hand sides selected by $X$ and $U$ become $(u + v)/2$ and $-u$, respectively.
One readily checks that $(X + U, U/2)$ is a list on $[1, \infty]$ for $\widehat P_2$.
The change of endpoints leaves the first row unchanged and doubles the second, giving $(X + U, U)$ on $[1, 2]$ for $P$ and hence for $K_-$.

How do we continue this list beyond $2$?
On $[2, \infty]$ both $(X + V, Y)$ and $(U, V, Y)$ satisfy~\eqref{eq:list-identities}.
Appending a zero to the shorter list and adding, we obtain the compatible family
\begin{equation}\label{eq:two-lists-example}
\begin{array}{c|ccc}
    & \lambda_0 & \lambda_1 & \lambda_2 \\ \hline
    {[1, 2]}      & X + U   & U   & 0 \\
    {[2, \infty]} & X + U + V & Y + V & Y
\end{array}
\end{equation}
The first row of the second list is positive in both positions used by the first list.

In general, by \Cref{lem:lift-lists} we can arrange that the lists up to $\sigma$ are supported on $I$.
It would thus suffice, for each $i \in I$, to obtain a list on $[\sigma, \infty]$ whose first row is positive in position $i$.
What do we know about such an $i$?
Precisely that~\eqref{eq:scaled-test} has no polynomial run.
To turn this fact into the desired list we first dispose of two cases in which we can reduce the dimension directly.

\section{Degenerate cases}\label{sec:degenerate}

Let $K$ be non-empty in dimension $d \ge 1$, let $H = \rec(K)$ and write $W = \mathcal{D}_\infty(H)$.
We first give two cases in which we can pass directly to a quotient of smaller dimension.
By \Cref{lem:lift-lists}, a compatible family for either quotient gives one for $K$.
It remains to see how to lift a regular run.

\subsection{Unbounded successors}\label{sec:unbounded}

Suppose that for some $e_0 \ne 0$ we have a chain
\begin{equation}\label{eq:continuing-chain}
  (0, e_0) \in H, \qquad (e_0, e_1), \ldots, (e_{d - 1}, e_d) \in H.
\end{equation}
Let $m \le d$ be the first index for which $e_0, \ldots, e_m$ are linearly dependent.
Set $E = \Span(\{e_0, \ldots, e_{m - 1}\})$ and define $P = K / E$.
The quotient has state dimension $d - m < d$.
Write
\[
  e_m = \sum_{i = 0}^{m - 1} \beta_i e_i.
\]
Let $I$ consist of the rows that vanish on each of the transitions
\[
  (0, e_0),\ (e_0, e_1),\ \ldots,\ (e_{m - 1}, e_m).
\]
To construct an eigenvector with eigenvalue $\rho$, we choose positive weights on these transitions so that their combined target is $\rho$ times their combined source.

Choose any $\rho > 1 + \max\{0, \beta_0, \ldots, \beta_{m - 1}\}$.
Starting with $\alpha_m = 1$, define the remaining weights backwards, for $i = m - 1, \ldots, 0$, by
\[
  \alpha_i = \rho \alpha_{i + 1} - \beta_i.
\]
Since $\rho - \beta_i > 1$, backward induction gives $\alpha_i \ge 1$ for every $i$.
Let
\[
  v_\rho = \sum_{i = 0}^{m - 1} \alpha_{i + 1} e_i.
\]
This vector is non-zero because its coefficient on the last basis vector is $\alpha_m = 1$.
The identities $\alpha_i + \beta_i = \rho \alpha_{i + 1}$ give
\begin{equation}\label{eq:fast-chain-transition}
  (v_\rho, \rho v_\rho)
    = \alpha_0 (0, e_0) + \sum_{i = 0}^{m - 1} \alpha_{i + 1} (e_i, e_{i + 1}) \in H.
\end{equation}
All coefficients are positive, so the transition $(v_\rho, \rho v_\rho)$ has zero slack exactly on $I$, independently of $\rho$.

For lifting, let $K_I$ be the relation defined by the affine constraints in $I$.
For any $\rho$ satisfying the bound above, both $v_\rho$ and $\rho v_\rho$ belong to $E$.
Adding a sufficiently large non-negative multiple of $(v_\rho, \rho v_\rho)$ to a transition of $K_I$ therefore satisfies the constraints not in $I$ while preserving the slacks on $I$ and the projection.
Together with $K \subseteq K_I$, this proves
\[
  P = K / E = K_I / E.
\]
Define the linear transformation $T \colon E \to E$ by $T(e_i) = e_{i + 1}$ for $0 \le i < m$.
By the definition of $I$, we have $A_I e + B_I T(e) = 0$ for every $e \in E$, so \Cref{thm:controlled-lifting} applies to $K_I$.

Let $\seq{u_n}$ be a regular $P$-run with rates at least $1$.
A tail lifts to a regular $K_I$-run $\seq{\widetilde u_n}$ using only those rates and possibly $1$.
Choose $\rho$ greater than all these rates and satisfying the bound above, and set $q_n = \rho^n v_\rho$.
Then $\widetilde u_n = o(\rho^n)$, whereas the slack of $\seq{q_n}$ is zero on $I$ and a positive multiple of $\rho^n$ on every row not in $I$.
A tail of $\seq{\widetilde u_n + q_n}$ is therefore a regular $K$-run with the same projection, using only the rates of $\seq{u_n}$ and possibly $1$ and $\rho$.
All rates of this lift are at least $1$.

Suppose now that no chain~\eqref{eq:continuing-chain} exists with $e_0 \ne 0$.
Consider the restriction
\begin{equation}\label{eq:pruning}
   H^\sharp = \{(x,x') \in H \colon x' \in \mathcal{D}_d(H)\}.
\end{equation}
This is a polyhedral cone relation, since the condition on $x'$ is obtained by projecting a polyhedron.
It has bounded successors since $H^\sharp(0) = \{0\}$.
It has exactly the same infinite runs and eigenvalues as $H$, since the run obtained by iterating an eigenvector is infinite.
We use $H^\sharp$ only to study $H$.
In particular we keep the original inequalities of $K$ when constructing the lists.

\subsection{Removing lines}\label{sec:lineality}

We continue to assume that there is no chain~\eqref{eq:continuing-chain} with $e_0 \ne 0$.
Consequently every infinite $H$-run starting at zero is identically zero.
In fact
\begin{equation}\label{eq:lineality}
   \lin(W) = \mathcal{D}_\infty(\lin(H))
           = \mathcal{D}_\infty(\{(x,x') \colon A x + B x' = 0\}).
\end{equation}
Indeed, for $x \in \lin(W)$ take infinite runs from $x$ and $-x$.
They sum to a run from zero, so they are negatives of each other, giving the first inclusion.
The reverse inclusion follows by negating an infinite run of $\lin(H)$.
The second equality follows from the description of $H$.

If $E = \lin(W)$ is non-zero, take $P = K/E$.
By \Cref{lem:linear-domain} there exists a linear successor $T$ on $E$ satisfying $A e + B T(e) = 0$ for every $e \in E$.
Hence \Cref{thm:controlled-lifting} lifts a tail of any regular $P$-run to a regular $K$-run, introducing only the rate $1$, if any.

\section{Regular runs and multiplier lists}\label{sec:regular-runs}

\subsection{Leaving the last difference free}\label{sec:finite-horizon}

Let $K$ be non-empty of dimension $d \ge 1$ and suppose that neither reduction of \Cref{sec:degenerate} applies.
As before write $H = \rec(K)$ and $W = \mathcal{D}_\infty(H)$.
Then $W$ is pointed.
If $W$ is non-zero, \Cref{lem:eigenvalue-existence} applied to $H^\sharp$ gives a largest eigenvalue of $H$.
If $W = \{0\}$, then $H$ has no eigenvalue.
In either case let
\[
   a = \max\bigl(\{1\} \cup \Lambda(H)\bigr).
\]
We shall use the following observation to construct the list on $[a,\infty]$.

\begin{lemma}\label{lem:finite-difference}
For any $h \in \R^k$, if the loop $A x + a B x' \ge h$ has no polynomial run, there exists a multiplier list on $[a, \infty]$ with $\lambda_0 h > 0$.
\end{lemma}

\begin{proof}
We would like to apply Farkas's lemma to the polynomial-run test of \Cref{sec:subexponential}, with the last difference left free.
For a positive integer $N$ consider the system in $z_0,\ldots,z_{N+1}$ given by
\begin{equation}\label{eq:free-difference}
    L_a(z_0) + B z_1 \ge h, \qquad L_a(z_j) + B z_{j+1} \ge 0 .
\end{equation}
Here the second inequality is imposed for $1 \le j \le N$.
If $N \ge d$ and $z_{d+1} = 0$, taking $a_j = a^{-j}z_j$ for $0 \le j \le d$ gives a solution of~\eqref{eq:polynomial-lp} for the loop in the statement.
We show that for sufficiently large $N$ the homogeneous inequalities alone force $z_{d+1} = 0$.

These inequalities give a path starting at $z_1$ in the cone relation
\[
    V = \{(u,v) \colon (u,a u + v) \in H\}.
\]
Observe that $V$ has no positive eigenvalue.
Indeed, an eigenvalue $t>0$ would give the eigenvalue $a+t$ of $H$.
Let $U$ consist of the transitions of $V$ admitting $d$ preceding and $d$ following transitions in $V$.
Thus $U$ is a polyhedral cone relation.
The only successor of zero in $U$ is zero.
Otherwise we would have a chain as in~\eqref{eq:continuing-chain} in $V$, giving a positive eigenvalue by the construction in \Cref{sec:unbounded}.
Applying the same argument to the reversed relation shows that zero is also the only predecessor of zero in $U$, since a positive eigenvalue of the reversed relation gives its reciprocal for $V$.

We claim that $\mathcal{D}_\infty(U)$ is pointed.
Otherwise, as in~\eqref{eq:lineality}, the subspace $E_0 = \mathcal{D}_\infty(\lin(U))$ would be non-zero.
Choose a linear successor $T$ on $E_0$ for $\lin(U)$.
Then $u \mapsto a u + T(u)$ is a successor on $E_0$ for $\lin(H)$, contradicting~\eqref{eq:lineality}.

If $\mathcal{D}_\infty(U)$ were non-zero, \Cref{lem:eigenvalue-existence} would give an eigenvalue of $U$.
This eigenvalue would have to be positive since zero has no non-zero predecessor.
It follows that $\mathcal{D}_\infty(U) = \{0\}$.
By bounded successors and closedness, any state starting arbitrarily long finite $U$-paths starts an infinite one, by the usual diagonal subsequence argument.
Thus the decreasing compact sets obtained by intersecting the $\mathcal{D}_j(U)$ with the unit sphere have empty intersection.
Hence $\mathcal{D}_m(U) = \{0\}$ for some $m$.

Take $N = 2d + m$.
Discarding the first and last $d$ transitions of the $V$-path leaves a $U$-path of length $m$ from $z_{d+1}$.
This gives $z_{d+1} = 0$ as required.
Consequently~\eqref{eq:free-difference} is infeasible.
Farkas's lemma supplies non-negative rows $\lambda_0, \ldots, \lambda_N$ with $\lambda_0 h > 0$.
Cancelling the coefficients of $z_0,\ldots,z_{N+1}$ gives exactly~\eqref{eq:list-identities} for $b = \infty$, the last identity coming from $z_{N+1}$.
\end{proof}

\subsection{Induction on the dimension}

We can now state and prove the strengthened induction hypothesis.

\begin{theorem}\label{thm:alternative}
For every linear constraint loop $K$ at least one of the following holds.
\begin{enumerate}
  \item $K$ has a regular run with all rates at least $1$.
  \item $K$ admits a compatible family of multiplier lists.
\end{enumerate}
In the second case we can take at most $d$ lists if $d \ge 1$.
\end{theorem}

\begin{proof}
We proceed by induction on $d$.

If $K$ is empty, Farkas's lemma gives a non-negative row $\lambda_0$ with $\lambda_0 A = \lambda_0 B = 0$ and $\lambda_0 c > 0$.
This single row gives a list on $[1,\infty]$.
Henceforth assume $K$ is non-empty.
In dimension zero we have a constant run.

Suppose $d \ge 1$ and let $H = \rec(K)$.
If there exists a chain~\eqref{eq:continuing-chain} with $e_0 \ne 0$, apply induction to the quotient of \Cref{sec:unbounded}.
Otherwise, if $W = \mathcal{D}_\infty(H)$ is not pointed, apply induction to the quotient of \Cref{sec:lineality}.
In either case a tail of a regular run lifts to a regular $K$-run with rates at least $1$.
A compatible family lifts by \Cref{lem:lift-lists} without increasing the number of lists.

Suppose neither reduction applies.
If $H$ has no eigenvalue greater than $1$, apply the polynomial-run test of \Cref{thm:polynomial-gap} to $K$.
Either we obtain a polynomial run or \Cref{lem:finite-difference} with $a = 1$ and $h = c$ gives a single list on $[1, \infty]$.
This includes the case $W = \{0\}$, when $H$ has no eigenvalue.
Indeed, in this case even the set $\mathcal{D}_\infty(K)$ is bounded.
To see this, restrict $K$ to transitions whose target starts a path of length $d$.
This leaves all infinite runs unchanged.
If the restriction is non-empty, its recession cone is $H^\sharp$, by homogenising the inequalities for the path and projecting.
It therefore has bounded successors, and the normalised-direction argument of \Cref{lem:asymptotic-directions} would give a unit vector in $W$ if $\mathcal{D}_\infty(K)$ were unbounded.

Suppose now that the largest eigenvalue $\sigma$ of $H$ exceeds $1$.
Every infinite $H$-run is a run of $H^\sharp$ in~\eqref{eq:pruning}, which has bounded successors, the same eigenvalues and the same non-zero pointed cone $W$.
Hence by \Cref{thm:cone-growth} every infinite run of $H/\sigma$ is sub-exponential.
We can therefore carry out the construction in \Cref{sec:scaling,sec:critical}.
With $I$ as in \Cref{sec:scaling} and $E$ as in~\eqref{eq:critical-subspace}, we have
\[
       P = K/E = K_I/E, \qquad \dim(E) > 0 .
\]
Apply the induction hypothesis to $\widehat P_\sigma$, which has dimension $d - \dim(E)$.

\emph{Suppose first that we obtain a regular run.}
By \Cref{lem:convert-run} we obtain a regular $P$-run with rates in $[1, \sigma)$.
A tail lifts to a regular $K$-run with rates in $[1, \sigma]$ by \Cref{lem:slower-lift}.

\emph{Suppose instead that we obtain a compatible family.}
By \Cref{sec:change-endpoints} we obtain lists for $P$ up to $\sigma$.
Lift them to $K$ using \Cref{lem:lift-lists} with $K_I$.
All their rows are supported on $I$.
The set $I$ cannot be empty, since the lifted first row has strictly positive product with $c$.
It suffices to give a list on $[\sigma,\infty]$ whose first row is positive on $I$.

For each $i \in I$, the loop~\eqref{eq:scaled-test} has no polynomial run by the definition of $I$.
Applying \Cref{lem:finite-difference} with $a = \sigma$ and $h = e_i$ gives a list on $[\sigma,\infty]$ whose first row is positive in position $i$.
Append zeros to make these lists equally long and add them.
The resulting list completes the family.

In this last case we added just one list.
The auxiliary loop is non-empty since $P$ is non-empty and every transition of $P$ can be extended backwards as in~\eqref{eq:discount}.
Its dimension is at least one, since in dimension zero non-emptiness gives a non-positive right-hand side, precluding a compatible family.
By induction we have used at most $d-\dim(E)+1 \le d$ lists in total.
\end{proof}

It remains to show that the two alternatives are mutually exclusive.
In fact a compatible family of multiplier lists rules out every infinite run.

\section{From multiplier lists to ranking functions}\label{sec:determinisation}

How do we read off a ranking function from the lists?
Consider the list $(U, V, Y)$ on $[2, \infty]$ used in~\eqref{eq:two-lists-example}.
As in the proof of \Cref{thm:polynomial-gap}, multiply each of its rows by $B$.
The resulting linear forms are $x$, $-y$ and $0$.
On $K_-$ we have
\[
       x' \ge 2 x, \qquad -y' \ge 2(-y) + x, \qquad 0 \ge -y .
\]
Thus as long as we stay in the guard, the first form is at least one, the second is bounded above by zero, and $2 y/x$ decreases by at least one.
We shall obtain inequalities of this kind in general.
The rate may now change in the course of a run, and we may have to compare more than two forms.

\subsection{Comparison with deterministic loops}

Fix an affine map $F \colon \R^d \to \R^d$.
We call
\[
  K_F = \{(x, F(x)) \colon (x, F(x)) \in K\}
\]
a \emph{determinisation} of $K$.
Its guard consists of the states at which the proposed update is allowed.
It need not contain every state having a $K$-successor.
As we shall see in \Cref{sec:compression}, if $K$ has an infinite run then it has a non-terminating determinisation, obtained by extending the affine map in \Cref{thm:overview-cone} to the whole space.

What does this tell us about rankings?
A ranking for $K$ must work for \emph{all} determinisations simultaneously, since every transition $(x, x')$ belongs to the determinisation with constant update $x'$.
We shall compare the successive states of a run with the orbit of a deterministic loop.
The update of this loop need not itself be allowed by $K$.

We describe the deterministic loops needed for such a comparison in arbitrary dimension.
For $r \ge 1$ and $n \ge 0$ take coordinates $z_{-1}, z_0, \ldots, z_n$.
The guard is $z_{-1} \ge 1$, $z_n \le 1$, and the update is given, for $0 \le j \le n$, by
\begin{equation}\label{eq:jordan-loop}
   J_r(z)_{-1} = r z_{-1},\qquad
   J_r(z)_j = r z_j + z_{j - 1}.
\end{equation}
The first guard inequality is invariant.

A \emph{region} is an intersection of finitely many strict or weak affine half-spaces.
A partition of $\R^d$ into non-empty regions $C_1, \ldots, C_l$ is \emph{ordered} if every transition from $C_i$ to $C_j$ satisfies $i \le j$.
Thus every union $C_i \cup \cdots \cup C_l$ is forward invariant.
The regions need not be visited consecutively, but once a run leaves a region it cannot return.

A \emph{comparison} on $C$ is an affine map $\phi$ taking $C$ into the guard of~\eqref{eq:jordan-loop} such that for every $(x, x') \in K$ with both endpoints in $C$,
\begin{equation}\label{eq:comparison}
   \phi(x') \ge J_r(\phi(x)).
\end{equation}
All inequalities are coordinatewise.
For example, on the guard of $K_-$ we can take $\phi(x, y) = (x, -y)$ and $r = 2$.
Along a path $x_0, \ldots, x_l$ in $C$ we have $\phi(x_i) \ge J_r^i(\phi(x_0))$ by monotonicity.
Thus the deterministic orbit also stays in the guard for at least $l$ steps.

\subsection{Ranking functions on ordered regions}\label{sec:ranking}

Suppose a run passes through a region with comparison coordinates $z = \phi(x)$.
The first coordinate $z_{-1}$ is already at least one.
How many of the subsequent coordinates have already reached one?
Take the first $i < n$ with $z_i < 1$, or $i = n$ if all the preceding coordinates are at least one.
Then $z_{i - 1} \ge 1$ and $z_i \le 1$.
All coordinates before $i$ stay at least one on the next internal step.
Consequently $i$ can only increase.
The tests just described give an ordered refinement into at most $n + 1$ regions.

Within one of these regions set $g(x) = z_{i - 1}$ and $f(x) = 1 - z_i$.
Write $f, f'$ for $f(x), f(x')$, and similarly for $g$.
On every internal transition,~\eqref{eq:comparison} gives
\begin{equation}\label{eq:local-descent}
   g' \ge r g,\qquad f' \le r f - g .
\end{equation}
Indeed, if $i > 0$ the term added to $r z_{i - 1}$ is at least one, and $1 - r z_i - z_{i - 1} \le r(1 - z_i) - z_{i - 1}$.
If $r > 1$, the form $f$ can increase on an internal transition.
Measured in units of $g$, it decreases by at least $1/r$ at every internal step.
For $K_-$ we have the stronger bound $z_0 = -y \le 0$, so we can take $f = -z_0 = y$ and $g = x$, recovering the quotient of \Cref{sec:overview}.

A run entering a region at $u$ can make at most $\lfloor r f(u)/g(u)\rfloor$ internal transitions since
\[
   \frac{r f'}{g'} \le \frac{f'}{g} \le \frac{r f}{g} - 1 .
\]
On leaving the region there is no restriction on the value of the new local bound.
Numbering the refined regions $1, \ldots, l$ in order, we obtain a ranking in lexicographically ordered $\N^2$ by assigning to $x \in C_i$ the pair
\[
   \bigl(l - i,\ \lfloor r_i f_i(x)/g_i(x)\rfloor\bigr) .
\]
In particular this ranking works simultaneously for every determinisation.

\subsection{Constructing the comparisons}\label{sec:comparisons}

It remains to construct comparisons on an ordered partition of the state space.

\begin{lemma}\label{thm:comparison}
Suppose that $K$ admits a compatible family of $s$ multiplier lists, each of length at most $N + 1$.
Then $\R^d$ admits an ordered partition into at most $1 + (s - 1)(N + 1)$ regions with a comparison on each region.
The rates are among the left endpoints of the intervals, and each comparison has at most $2N + 2$ coordinates.
\end{lemma}

In dimension zero the condition $\lambda_0 c > 0$ on the first list implies that $K$ is empty, so the constant comparison $(1, 0)$ at rate $1$ suffices.
Assume henceforth that $d \ge 1$.
We first explain how the comparisons at two successive rates are related.
Suppose that at rate $a$ we have affine forms $F_{-1}, F_0, \ldots, F_n$ satisfying the transition inequalities of~\eqref{eq:comparison}, with $F_{-1}(x) \ge 1$.
What do we do if $F_n(x) > 1$?

We shall construct a second list of forms at the next rate $b$.
If $F_n(x) > 1$, some form in the second list will have value at least one at $x$.
The first such form will grow by a factor of at least $b$ on every transition from $x$.
It can therefore serve as the first coordinate of the next comparison.

Append zeros to each multiplier list to give it length $N + 1$.
Fix an interval with endpoints $a, b$ and write $\lambda_0, \ldots, \lambda_N$ for its list.
Suppose first that $b$ is finite.
We read the identities~\eqref{eq:list-identities} from both ends of the list.
Replace each pair of neighbours $u, v$, in that order, by the row $w = (u + v)/(b - a)$, giving a list shorter by one.
Since $v L_a(x) + u L_b(x) = 0$, we have
\[
    w L_a(x) = -u B x, \qquad
    w L_b(x) = v B x .
\]
In particular consecutive rows of the new list again satisfy the middle identity in~\eqref{eq:list-identities}.
Repeat until only one row remains.
Write $\eta_j$ and $\theta_j$ for the first and last rows after $j$ repetitions, starting with $\eta_0 = \lambda_0$ and $\theta_0 = \lambda_N$.
With $\eta_{-1} = \theta_{-1} = 0$ we have, for $0 \le j \le N$,
\begin{equation}\label{eq:two-lists}
  \eta_j L_a(x) = -\eta_{j - 1} B x, \qquad
  \theta_j L_b(x) = \theta_{j - 1} B x, \qquad
  \eta_N = \theta_N .
\end{equation}
The last equality holds because only one row remains after $N$ repetitions.
All rows are non-negative, and every $\eta_j$ is positive on $\supp(\lambda_0)$ since it contains a positive multiple of $\lambda_0$.

On the last interval,~\eqref{eq:list-identities} gives the first identity in~\eqref{eq:two-lists} directly for the rows $\lambda_j$, together with $\lambda_N B = 0$.
We shall again need the first $N$ rows to be positive on $\supp(\lambda_0)$.
To this end add copies of the list delayed by $0, \ldots, N$ positions.
More precisely, extend $\lambda_j$ by zero outside $0 \le j \le N$ and set
\[
     \eta_j = \sum_{i = 0}^N \lambda_{j - i}
\]
for $0 \le j \le 2N$.
Since $\lambda_N B = 0$, the first identity in~\eqref{eq:two-lists} still holds throughout the longer list, and $\eta_{2N} B = 0$.
Each of $\eta_0, \ldots, \eta_N$ contains $\lambda_0$.

\subsection{Choosing the regions}\label{sec:choosing-regions}

We process the endpoints in increasing order.
At $a = 1$ take $g = 1$ as the first coordinate of the comparison.
At a subsequent endpoint $a$ we shall have $N + 1$ possible first coordinates $g(x) = w x + \kappa_{-1}$.
The row $w$ will be a multiple of one of the rows $\theta_j B$ from the preceding interval.
We explain how to use any of these forms as the first coordinate while keeping the same last coordinate.

Let $I = \supp(\lambda_0)$ for the list starting at $a$.
We need forms $F_j$ with $F_j(x') \ge a F_j(x) + F_{j - 1}(x)$, starting with $F_{-1} = g$.
If we took the same multiple of $\eta_j B x$ as the linear part of each $F_j$ for $j \ge 0$, then~\eqref{eq:two-lists} would give the desired contribution from the preceding form for $j \ge 1$.
At $j = 0$, however, we would be missing the term $w x$ coming from $g$.
Can we correct the rows without changing the last one?

We seek signed rows $W_0, \ldots, W_N$ supported on $I$ satisfying the following identities, with the middle one imposed for $1 \le j \le N$.
\begin{equation}\label{eq:multiplier-residuals}
       W_0 L_a = -w, \qquad W_j L_a = -W_{j - 1}B, \qquad W_N = 0 .
\end{equation}
At $a = 1$ we have $w = 0$ and can take all $W_j = 0$.
Otherwise let $[u, a]$ be the preceding interval with row polynomial $Q$.
We have $Q(t)(L_u + t L_a) = 0$ by~\eqref{eq:list-polynomial}.
How do we obtain $B$ and $L_a$ in place of $L_u$ and $L_a$?
Since $L_u - L_a = -(a - u)B$, write
\[
       Q(-1 - (a - u)t) = \sum_{i = 0}^N t^i \nu_i .
\]
The identity becomes
\[
       \biggl(\sum_{i = 0}^N t^i \nu_i\biggr)(B + t L_a) = 0 .
\]
Thus $\nu_i B = -\nu_{i - 1}L_a$ for $0 \le i \le N$, where $\nu_i = 0$ for negative indices.

The change of variable is invertible, so the rows $\nu_i$ span the same space as the preceding list.
By compatibility they are supported on $I$.
As $w$ is a multiple of some $\theta_j B$ from that list, it is a linear combination of the $\nu_i B$.
By linearity it suffices to solve~\eqref{eq:multiplier-residuals} for $w = \nu_i B$.
But then we can simply take $W_j = \nu_{i - j - 1}$.

Let $n = N$ on a bounded interval and $n = 2N$ on the last interval, extending the rows $W_j$ by zero for $j > N$.
For each choice of $g$ set $Z_j = M \eta_j + W_j$ for $0 \le j \le n$.
At this endpoint we can choose $M > 0$ sufficiently large to make all these rows non-negative for every choice of $g$, since $\eta_j$ is positive on $I$ for $j < N$ and $W_j = 0$ for $j \ge N$.
Set $F_{-1} = g$ and $F_j(x) = Z_j B x + \kappa_j$.
On every transition $(x, x') \in K$ we have
\[
     Z_j B x' \ge a Z_j B x - Z_j L_a(x) + Z_j c .
\]
Writing $F_j, F'_j$ for $F_j(x), F_j(x')$ and using the identities for $\eta_j$ and $W_j$ gives
\[
     F'_j \ge a F_j + F_{j - 1} + Z_j c - (a - 1)\kappa_j - \kappa_{j - 1} .
\]
For $a > 1$ choose the constants successively so that $(a - 1)\kappa_j \le Z_j c - \kappa_{j - 1}$.
At $a = 1$ we have $\eta_0 c = \lambda_0 c > 0$ and $\kappa_{-1} = 1$.
First enlarge $M$ so that $Z_0 c \ge 1$, and then take $\kappa_{j - 1} \le Z_j c$ for $1 \le j \le n$.
In either case, for $0 \le j \le n$ we obtain
\begin{equation}\label{eq:forward-forms}
     F'_j \ge a F_j + F_{j - 1} .
\end{equation}
Since $W_n = 0$, the linear part of $F_n$ is independent of the choice of $g$.
We may also take its constant term arbitrarily small and common to all the lists.

If $b$ is finite, define the possible first coordinates at $b$ by
\[
    G^b_j(x) = M \theta_j B x + e_j, \qquad
    (b - 1)e_j = M \theta_j c + e_{j - 1} - 1
\]
for $0 \le j \le N$, with $G^b_{-1} = 0$ and $e_{-1} = 0$.
The second identity in~\eqref{eq:two-lists} gives
\begin{equation}\label{eq:reverse-forms}
    G^b_j(x') \ge b G^b_j(x) - G^b_{j - 1}(x) + 1 .
\end{equation}
Since $\eta_N = \theta_N$, taking $\kappa_N \le e_N$ ensures $F_N \le G^b_N$ everywhere.
On the last interval $\eta_{2N} B = 0$, so we may take $F_{2N} \le 0$ everywhere.

It remains to choose the comparison at a state $x$.
Take the largest finite endpoint $a > 1$ for which some $G^a_j(x) \ge 1$, and then the least such $j$.
Use $g = G^a_j$ and the list $F_0, \ldots, F_n$ constructed for this choice.
If no test succeeds take $a = 1$ and $g = 1$.
These are affine tests, so each choice defines a region.
Discard empty regions.

By~\eqref{eq:reverse-forms}, the chosen form satisfies $g(x') \ge a g(x)$, since $G^a_{j - 1}(x) < 1$.
For the default choice the inequality holds with equality.
Thus the rate can only increase, and at a fixed rate the index can only decrease.
We order the regions by increasing rate and within each rate by decreasing index.

Why is the last coordinate bounded above in the chosen region?
If the next endpoint $b$ is finite, all its tests have failed, so $F_N(x) \le G^b_N(x) < 1$.
On the last interval we already have $F_{2N}(x) \le 0$.
Consequently the affine map
\[
   \phi(x) = \bigl(g(x), F_0(x), \ldots, F_n(x)\bigr)
\]
takes the region into the required guard and satisfies~\eqref{eq:comparison} on its internal transitions by~\eqref{eq:forward-forms}.

We have one default choice and at most $N + 1$ choices for each endpoint above $1$.
The longest comparison has $2N + 2$ coordinates.
This proves \Cref{thm:comparison}.\hfill\qedsymbol

\subsection{Existence of regular runs and ranking functions}

We have proved the following.

\begin{theorem}\label{thm:ranking}
A loop $K$ terminates if and only if it admits a finite ordered partition such that on each region there exist affine forms $f \ge 0$, $g \ge 1$ and a real number $r \ge 1$ satisfying~\eqref{eq:local-descent} on internal transitions.
For $d \ge 1$ we can use at most $d$ different rates.
\end{theorem}

\begin{proof}
Such a partition gives a ranking function by \Cref{sec:ranking}.
Conversely, if $K$ terminates it has no regular run, so \Cref{thm:alternative} supplies a compatible family of multiplier lists.
By \Cref{thm:comparison} we obtain an ordered partition with a comparison on each region.
Refining the partition as in \Cref{sec:ranking} gives the required forms.
Only the left endpoints of the intervals are used as rates.
\end{proof}

In particular the two alternatives in \Cref{thm:alternative} are mutually exclusive.
Indeed, the construction of the ranking function from the lists uses no assumption about the runs of $K$.

\begin{corollary}\label{thm:regular-runs}
Every linear constraint loop with an infinite run has a regular run with all rates at least $1$.
\end{corollary}

\begin{proof}
An infinite run precludes a ranking function, hence also a compatible family of multiplier lists.
The result follows from \Cref{thm:alternative}.
\end{proof}

Although our ranking functions take values in $\N^2$, every state of a terminating loop over $\R$ has \emph{finite height}, i.e., the lengths of runs from that state are bounded.
In fact the bound is uniform on any bounded set of initial states.
To see this, argue by induction on $d$, assuming $K$ is non-empty and $d \ge 1$.
If a chain~\eqref{eq:continuing-chain} exists with $e_0 \ne 0$, the quotient of \Cref{sec:unbounded} terminates, since otherwise \Cref{thm:regular-runs} gives a regular run whose tail lifts to $K$.
Now apply induction, observing that projection preserves lengths of runs and maps bounded sets to bounded sets.

If no such chain exists, discard the last $d$ steps of each sufficiently long run.
These shortened runs lie in the restriction of $K$ to transitions with target in $\mathcal{D}_d(K)$, which has bounded successors as in the proof of \Cref{thm:alternative}.
For bounded initial states the estimate in \Cref{sec:preliminaries} thus bounds the states at each fixed position.
Arbitrarily long runs would then give an infinite run by a diagonal subsequence argument and closedness.

\section{Compressing regular runs}\label{sec:compression}

We start with a consequence of \Cref{thm:regular-runs}.
Recall that $\Delta(K)$ is the set of increments $x' - x$ of transitions $(x, x') \in K$.

\begin{corollary}\label{cor:increment-test}
Let $K$ be a linear constraint loop, $H = \rec(K)$ and $W = \mathcal{D}_\infty(H)$.
Then $K$ terminates if and only if $\Delta(K) \cap W = \varnothing$.
\end{corollary}

\begin{proof}
Suppose that $K$ has an infinite run.
By \Cref{thm:regular-runs}, we can choose a regular $K$-run $\seq{x_n}$ with all rates at least $1$.
If a regular scalar sequence $\seq{h_n}$ is eventually non-negative and all its rates are at least $r > 0$, then $h_{n + 1} - r h_n$ is eventually non-negative, as follows by inspecting its dominant exponential-polynomial term.
Applying this observation with $r = 1$ to each constraint slack shows that $\seq{x_{n + 1} - x_n}$ is an $H$-run on a tail.
Thus $x_{n + 1} - x_n \in \Delta(K) \cap W$ for all sufficiently large $n$.

Conversely, choose $(x, y) \in K$ with $y - x \in W$ and an $H$-run $\seq{u_n}$ starting at $y - x$.
Setting $x_n = x + \sum_{j = 0}^{n - 1} u_j$ gives an infinite $K$-run since
\[
   (x_n, x_{n + 1}) = (x, y) + \sum_{j = 0}^{n - 1} (u_j, u_{j + 1}) \in K . \qedhere
\]
\end{proof}

For instance, in $K_+$ the transition from $(1, 0)$ to $(2, 1)$ has increment $(1, 1)$, which starts an infinite run of the recession cone.
For $K_-$ we have $W = \{(0, y) \colon y \ge 0\}$, whereas the first coordinate of any increment is at least one.

We need not compute $W$.
If $\Delta(K)$ meets $W$, we shall find a cone in $W$ which is recurrent for $H$, meets $\Delta(K)$ and is generated by at most $d$ linearly independent vectors.

We now prove \Cref{thm:overview-cone}.
An affine map as in the statement gives an infinite run by iteration.
Conversely, suppose that $K$ has an infinite run and choose a regular $K$-run $\seq{x_n}$ as in the proof of \Cref{cor:increment-test}.
Write $a_n^{(1)} = x_{n + 1} - x_n$ and let $\ell$ be the order of this first-difference sequence.
If $\ell = 0$, the run is constant, and we take $C = \{x_0\}$ with $F(x_0) = x_0$.
Assume henceforth that $\ell > 0$.

We have seen that $\seq{a_n^{(1)}}$ is an $H$-run on a tail.
List its rates in non-decreasing order as $r_1, \ldots, r_\ell$, repeating each rate one more time than the degree of its polynomial factor.
For each $i$ with $1 \le i \le \ell$, define
\[
  a_n^{(i + 1)} = a_{n + 1}^{(i)} - r_i a_n^{(i)}.
\]
Before the $i$th difference, every remaining rate is at least $r_i$.
Applying the observation in the proof of \Cref{cor:increment-test} to the slacks at each step shows that each sequence is an $H$-run on a tail, and the chosen multiplicities give $a_n^{(\ell + 1)} = 0$.
The sequence $\seq{a_n^{(\ell)}}$ is a non-zero pure exponential with rate $r_\ell$.
Replacing $\seq{x_n}$ by a tail, we may assume that all the sequences $\seq{a_n^{(i)}}$ are $H$-runs.

We construct a cone $Q = \cone(\{v_1, \ldots, v_m\})$ with linearly independent vectors $v_1, \ldots, v_m$, each of which has an $H$-successor in $Q$.
We proceed backwards through the sequences, adding a vector only when it lies outside the span of those already chosen.
After treating $\seq{a_n^{(i)}}$, its coordinates in $v_1, \ldots, v_m$ will be strictly positive on a tail, and every sequence $\seq{a_n^{(j)}}$ with $i < j \le \ell + 1$ will lie in $Q$ on a tail.
Start with $m = 1$, $v_1 = a_0^{(\ell)}$, and $Q = \cone(\{v_1\})$.
Then $a_n^{(\ell)} = r_\ell^n v_1$, and $r_\ell v_1$ is an $H$-successor of $v_1$ in $Q$.

Suppose that $\seq{a_n^{(i + 1)}}$ has been treated, where $1 \le i < \ell$.
Choose $N$ such that, for every $n \ge N$, the vector $a_n^{(i + 1)}$ has strictly positive coordinates $\alpha_n$ in the current basis $v_1, \ldots, v_m$, and all later sequences lie in $Q$.
The recurrence for $a_n^{(i + 1)}$ gives $\alpha_{n + 1} \ge r_{i + 1} \alpha_n$, since $a_n^{(i + 2)} \in Q$.
Iterating the recurrence for $a_n^{(i)}$ gives, for $l \ge 1$,
\[
    r_i^{-l} a_{N + l}^{(i)}
      = a_N^{(i)} + \sum_{h = 0}^{l - 1} r_i^{-h - 1} a_{N + h}^{(i + 1)} .
\]
Since $r_{i + 1} \ge r_i$, the sum has coordinates at least $(l/r_i)\alpha_N$ in the current basis.
If $a_N^{(i)}$ belongs to $\Span(Q)$, these eventually dominate any negative coordinates of $a_N^{(i)}$.
Thus $a_n^{(i)}$ has strictly positive coordinates on a tail and no change to $Q$ is needed.

Otherwise add $v_{m + 1} = a_N^{(i)}$ to the basis and enlarge $Q$ accordingly.
The new generator has successor $r_i v_{m + 1} + a_N^{(i + 1)}$ in the enlarged cone.
The same formula shows that every $a_{N + l}^{(i)}$ with $l \ge 1$ has strictly positive coordinates in the enlarged basis.
The previously chosen successors still belong to the cone.

After treating $\seq{a_n^{(1)}}$, the resulting cone $Q$ contains a tail of this first-difference sequence.
Its defining vectors remain linearly independent, so $m \le d$.
Define $T \colon \Span(Q) \to \Span(Q)$ by sending each $v_j$ to its chosen $H$-successor in $Q$ and extending linearly.
Linear independence makes this extension well-defined.
Taking non-negative linear combinations of the chosen transitions shows that every $v \in Q$ satisfies
\[
  T(v) \in Q, \qquad (v, T(v)) \in H.
\]
Choose $N$ with $a_N^{(1)} \in Q$, set $x = x_N$ and $y = x_{N + 1}$, and write $G = [v_1\ \cdots\ v_m]$.
Then $(x, y) \in K$ and $y - x = a_N^{(1)} \in Q$.
Set $C = x + Q = x + G \Rplus^m$ and define, for every $v \in Q$,
\[
  F(x + v) = y + T(v).
\]
This map is affine, and $y - x \in Q$ and $T(Q) \subseteq Q$ give $F(C) \subseteq C$.
For every $v \in Q$, we have
\[
  (x + v, F(x + v)) = (x, y) + (v, T(v)) \in K. \tag*{\qedsymbol}
\]

We can now make the decision procedure explicit.
Write $y - x = G \lambda$ and express the chosen successors of the generators in the columns of a non-negative matrix $U$.
For some $0 \le m \le d$ we obtain the quadratic system
\begin{equation}\label{eq:quadratic}
   A x + B (x + G \lambda) \ge c, \qquad
   A G + B G U \ge 0, \qquad \lambda \ge 0, \qquad U \ge 0 .
\end{equation}
Here $G$ has $m$ columns, $\lambda \in \R^m$ and $U \in \R^{m \times m}$.
Conversely, given any solution, the affine map $\alpha \mapsto x + G \alpha$ takes each step of the update $\alpha \mapsto \lambda + U \alpha$ on $\Rplus^m$ to a transition of $K$.
Starting at $\alpha = 0$ gives an infinite run, even if the columns of $G$ are dependent.
This proves decidability in \Cref{thm:main}.

The construction also gives a bound on the degrees of the polynomial factors.

\begin{corollary}\label{cor:order}
Suppose $1 \in S \subseteq [1,\infty)$ and $K$ admits a regular run with all rates in $S$.
Then it admits such a run satisfying
\begin{equation}\label{eq:compressed-order}
   \sum_{\mu_j = 1} \deg(p_j) +
   \sum_{\mu_j > 1} \bigl(\deg(p_j) + 1\bigr) \le d .
\end{equation}
In particular, the order of the run is at most $d + 1$.
\end{corollary}

\begin{proof}
Apply the preceding construction to the given run.
Each new generator has a successor equal to a multiple of itself plus a non-negative combination of the preceding generators.
The multiplier is a rate of the first differences of the given run, and thus belongs to $S$.
In the basis of the generators the map $T$ is represented by a triangular matrix $U$ of size $m \le d$ with these multipliers on the diagonal.
Write $y - x = G \lambda$.
The successive differences of the orbit of $x$ under $F$ are $G U^n \lambda$.
A Jordan block of size $b$ for $\mu$ contributes $\mu^n$ times a polynomial of degree at most $b - 1$.
Taking partial sums raises the degree by one at rate $1$, preserves it at larger rates and may introduce a constant.
This gives~\eqref{eq:compressed-order}, also when $m = 0$.
\end{proof}

For rational input, non-termination over $\R$ belongs to NP~\cite{WangTan2026,ZhaoZhaoGan2026}.
\Cref{cor:order} bounds the number of rates greater than one by $d$.
To obtain the NP bound by guessing these rates one also needs polynomial bounds on their descriptions and a polynomial-time test for a run with the given rates.

\section{Compressing the multiplier lists}\label{sec:list-compression}

The induction bounds the number of intervals, but how long are the individual lists?
If we allow ourselves to change the endpoints, $d + 1$ rows per list suffice.
Assume $d, k \ge 1$ and write
\begin{equation}\label{eq:spectrum-count}
   B_{d,k} = \sum_{j = 1}^{\min(d,k)} j \binom{k}{j}.
\end{equation}

\begin{theorem}\label{thm:short-lists}
Suppose that $K$ admits a compatible family of multiplier lists.
Then it admits such a family on at most $1 + B_{d,k}$ intervals, with at most $d + 1$ rows in each list.
\end{theorem}

\begin{proof}
In this proof we use $L_r(x) = A x + r B x$ also for complex $r$, extending the maps by linearity.
For a set $J$ of rows write $L_{r,J}$ for the restriction of $L_r$ to these rows.
Suppose they are linearly independent at some real $r_0$.
At how many complex values of $r$ can they become dependent?
Choose a linear right inverse $U$ of $L_{r_0,J}$.
If the rows are dependent at $r$, then the map
\[
   x \longmapsto L_{r,J}(U(x)) = x + (r - r_0) B_J U(x)
\]
is singular.
Thus $1/(r_0 - r)$ is an eigenvalue of the fixed map $x \mapsto B_J U(x)$, giving at most $|J|$ possibilities.
Take as finite endpoints $1$ and the real parts greater than $1$ of all such exceptional values over all choices of $J$.
Since $|J| \le d$, this gives the claimed bound on the number of intervals.

Consider consecutive endpoints $a < b$, allowing $b = \infty$ after the last finite endpoint.
Write $F_t(x) = L_a(x) + t L_b(x)$.
For finite $b$ and $t \ne -1$ this equals $(1 + t) L_{r(t)}(x)$, where
\[
   r(t) = \frac{a + b t}{1 + t}.
\]
For $b = \infty$ we have $F_t = L_{r(t)}$ with $r(t) = a + t$.
In either case $a < \realpart(r(t)) < b$ whenever $\realpart(t) > 0$.
For finite $b$ this follows by writing $r(t) = b - (b - a)/(1 + t)$.

Recall from~\eqref{eq:list-polynomial} that a list on $[a, b]$ is given by a row polynomial $Q$ with non-negative coefficients satisfying $Q(t)F_t = 0$ identically.
For $t > 0$ its support is the support of the whole list, whereas $Q(0)$ is the first row.
We use this observation first for the old lists and then for the new ones.

Take the old interval immediately to the right of $a$, say with endpoints $u, v$, and let $S_a$ be the support of its list.
For $r$ in the interior of this interval evaluate its row polynomial at $(r - u)/(v - r)$, or at $r - u$ if $v = \infty$, and normalise the row to have sum one.
This gives a non-negative row $y(r)$ with support $S_a$ satisfying $y(r)L_r(x) = 0$ for all $x$.
Let $y_a$ be its limit as $r$ decreases to $a$.
If $a = u$ this is the normalised first row, and otherwise its support is $S_a$.
In particular $y_1 c > 0$.
Moreover $S_a \subseteq \supp(y_b)$ for finite $b$, since the support of each old list is contained in that of the first row of the next list.

It therefore suffices to obtain a row polynomial of degree at most $d$ annihilating $F_t$, with constant coefficient $y_a$ and all coefficients non-negative and supported on $S_a$.
Take a sequence of positive $t$ tending to zero.
For all sufficiently small such $t$, write $y(r(t))$ as a convex combination of vertices of the polytope of non-negative rows $w$ supported on $S_a$ with $w\mathbf{1} = 1$ and $w F_t = 0$.
On the support $I$ of a vertex the space of dependences is one-dimensional.
Otherwise we could perturb the vertex in both directions along a non-zero dependence of sum zero supported on $I$.
Thus the support determines the vertex.
Passing to a subsequence we may assume that the same supports occur and that the weights converge.

Fix one such support $I$.
Choose $d + 1$ distinct values $t_0, \ldots, t_d$ from the subsequence, with corresponding vertices $w_0, \ldots, w_d$.
How do we interpolate multiples of these rows so as to obtain a dependence for every $t$?
Since the $d + 1$ linear forms $w_i L_b$ on $\R^d$ are linearly dependent, we can choose real numbers $\alpha_0, \ldots, \alpha_d$, not all zero, such that $\sum_{i = 0}^d \alpha_i w_i L_b = 0$.
Let
\[
   P(t) = \sum_{i = 0}^d \alpha_i w_i \prod_{j \ne i} (t - t_j).
\]
This row polynomial has degree at most $d$ and is non-zero, as is seen by evaluating it at any $t_i$ with $\alpha_i \ne 0$.
Since $w_i F_{t_i} = 0$, we have $w_i F_t = (t - t_i) w_i L_b$ and hence
\[
   P(t) F_t = \biggl(\prod_{j = 0}^d (t - t_j)\biggr)
              \sum_{i = 0}^d \alpha_i w_i L_b = 0 .
\]
Dividing the entries of $P$ by their greatest common divisor, we may assume that $P(t) \ne 0$ for every complex $t$.
In particular $P(t_0)$ is a non-zero multiple of $w_0$ by the one-dimensionality of the space of dependences on $I$.

Why can we take all the coefficients of $P$ to be non-negative?
If an entry indexed by $i \in I$ vanishes at $\lambda$ with $\realpart(\lambda) > 0$, the non-zero row $P(\lambda)$ gives a dependence on $I \setminus \{i\}$ at $r(\lambda)$.
These rows are independent at $r(t_0)$ by the one-dimensionality just proved.
This contradicts the choice of consecutive endpoints.
Thus every non-zero entry has all its roots in the closed left half-plane.
Its real linear factors and the quadratic factors corresponding to conjugate pairs have non-negative coefficients when made monic.
Choosing the sign of $P$ so that $P(t_0)$ is a positive multiple of $w_0$ therefore gives the claim.

Normalise $P$ so that $P(0)\mathbf{1} = 1$.
Along the subsequence the vertex with support $I$ equals $P(t)/(P(t)\mathbf{1})$, and hence tends to $P(0)$.
Taking the convex combination of the resulting polynomials with the limiting weights gives the required polynomial with constant coefficient $y_a$.
\end{proof}

We can now bound the number of regions in \Cref{thm:ranking}.

\begin{corollary}\label{cor:region-count}
For $d, k \ge 1$ every terminating loop admits a ranking as in \Cref{thm:ranking} with at most
\begin{equation}\label{eq:region-count}
      (2 d + 1)\bigl(1 + (d + 1)B_{d, k}\bigr)
\end{equation}
regions.
\end{corollary}

\begin{proof}
Apply \Cref{thm:short-lists} to the family given by \Cref{thm:alternative}.
We can now take $s \le 1 + B_{d, k}$ and $N = d$ in \Cref{thm:comparison}.
Each comparison gives at most $2 d + 1$ regions after the refinement of \Cref{sec:ranking}.
\end{proof}

The compression can change the endpoints of the intervals.
Thus the bound on the number of regions and the bound of $d$ on the number of rates in \Cref{thm:ranking} apply to possibly different rankings.

\section{Ranking trees, bounds and coefficients}\label{sec:ranking-trees}

How do we check that no transition goes to an earlier region?
For a given partition we could check all pairs of regions.
The construction in \Cref{sec:choosing-regions} allows us to check this property one affine test at a time.

\subsection{Ranking trees}

Consider a finite binary tree with root region $\R^d$.
At an internal node with region $C$ choose an affine form $h$ and a number $\sigma \ge 0$ such that on every transition with both endpoints in $C$ we have
\begin{equation}\label{eq:tree-cut}
    h(x') \ge \sigma h(x) + 1 .
\end{equation}
Give the left and right children the respective regions
\[
    C \cap \{x \colon h(x) \le 0\}, \qquad
    C \cap \{x \colon h(x) \ge 0\}.
\]
At each leaf require affine forms $f \ge 0$, $g \ge 1$ on its region and a rate $r \ge 1$ satisfying~\eqref{eq:local-descent} on the internal transitions.
We call such a tree a \emph{ranking tree}.

To evaluate the ranking at $x$, follow the left child if $h(x) < 0$ and the right child otherwise.
Thus a point on the hyperplane is included in both children for the purpose of checking the inequalities, but belongs to a unique leaf when evaluating the ranking.
Number the leaves from left to right and use the ranking of \Cref{thm:ranking}.
Indeed, if the paths for $x$ and $x'$ first differ at a node, then~\eqref{eq:tree-cut} precludes the case $h(x) \ge 0$ and $h(x') < 0$.
Thus a transition either stays in the same leaf or goes to a later one.

\begin{theorem}\label{thm:ranking-tree}
A linear constraint loop terminates if and only if it admits a ranking tree.
For $d, k \ge 1$ we can take at most $(2d + 1)(1 + (d + 1) B_{d,k})$ leaves and depth at most $(d + 1) B_{d,k} + 2d$.
\end{theorem}

\begin{proof}
It remains to construct a tree for a terminating loop.
In dimension zero a terminating loop is empty and a single leaf suffices.
In positive dimension use the compressed lists with $N = d$ as in the proof of \Cref{cor:region-count}.
First perform the tests $G^b_j \ge 1$ of \Cref{sec:choosing-regions} in decreasing order of $b > 1$ and, for each $b$, in increasing order of $j$.
Continue to the next test on the left and use the corresponding comparison on the right.
If all tests fail use the comparison at rate $1$.

At the test for $G^b_j$ we have $G^b_{j - 1} \le 1$, including when $j = 0$ since $G^b_{-1} = 0$.
Thus~\eqref{eq:reverse-forms} gives $G^b_j(x') \ge b G^b_j(x)$.
Taking $h = (G^b_j - 1)/(b - 1)$ gives~\eqref{eq:tree-cut} with $\sigma = b$.
The comparison chosen at rate $a$ still satisfies $g \ge 1$ and $F_n \le 1$ on the whole closed region.
Indeed, if the next endpoint $b$ is finite then $F_n \le G^b_d \le 1$ there, and on the last interval $F_n \le 0$ everywhere.

Now test $F_i \ge 1$ for $i = 0, \ldots, n - 1$, continuing on the right.
At each such node $F_{i - 1} \ge 1$, with $F_{-1} = g$.
By~\eqref{eq:forward-forms}, the form $h = F_i - 1$ satisfies
\[
    h(x') \ge a h(x) + a \ge a h(x) + 1 .
\]
On the left take $f = 1 - F_i$ and use $F_{i - 1}$ as the denominator.
If every test succeeds take the same forms with $i = n$.
The proof in \Cref{sec:ranking} applies with weak inequalities on both children.

We have at most $(d + 1) B_{d,k}$ tests in the first list and at most $2d$ in each refinement.
This gives the asserted bounds.
\end{proof}

A binary tree with $l$ leaves has $l - 1$ internal nodes, so at most $l - 1$ distinct hyperplanes are needed.
For fixed $d$, both the number of regions and the number of hyperplanes are $O(k^d)$.
For arbitrary $d, k \ge 1$ both counts are $2^{O(\sqrt{dk})}$.
Indeed, $B_{d,k} \le d \binom{d + k}{d}$ by Vandermonde's identity.
Writing $u = \min(d, k)$ and $v = \max(d, k)$, we have
\[
   \log \binom{d + k}{d} \le u \bigl(1 + \log(1 + v/u)\bigr) = O(\sqrt{dk}).
\]

\subsection{Coefficients and verification}

Given a ranking tree, all the conditions on its nodes are implications between systems of linear inequalities.
Each can be checked by linear programming.
For instance, to check~\eqref{eq:tree-cut} we minimise $h(x') - \sigma h(x)$ over the transitions with both endpoints in the region of the node.
If this set is empty the condition holds vacuously.

For algebraic input all the coefficients of the tree can be taken to be real algebraic.
Indeed, for each tree shape the conditions on the unknown affine forms and rates are first-order over the reals.
By \Cref{thm:ranking-tree} it suffices to consider finitely many shapes.
Real quantifier elimination therefore gives a decision procedure for termination and a way of constructing a ranking whenever one exists.

Can the coefficients in \Cref{thm:ranking} always be taken to be rational?
Even for loops with integer coefficients the answer is negative.
Consider the deterministic loop on $x, y \in \R^2$ with guard $x \ge 0$, $y \ge \mathbf{1}$ and simultaneous updates
\[
    x' = M x - y, \qquad y' = M y, \qquad
    M = \begin{pmatrix} 0 & 2 \\ 1 & 0 \end{pmatrix}.
\]
Write $r = \sqrt{2}$ and $w = (1, \sqrt{2})$.
Since $w M = r w$, the forms $f = w x$ and $g = w y$ satisfy~\eqref{eq:local-descent} with equality on the guard.
The quotient $r f/g$ drops by exactly one.
Place the disabled states last, partitioning them according to the first failed guard inequality.

Consider any ordered partition and forms as in \Cref{thm:ranking}.
For positive rational vectors $u, v$ start the loop at $(t^2 u, t v)$.
As $M^2 = 2 I$, the first three states are
\[
    (t^2 u, t v),\qquad (t^2 M u - t v, t M v),\qquad
    (2t^2 u - 2t M v, 2t v).
\]
All three are enabled for sufficiently large $t$.
Choose $u, v$ so that for every test and every local form, each non-zero linear part in the first block is non-zero on $u$ and each non-zero linear part in the second block is non-zero on $v$.
This only excludes finitely many hyperplanes.
Every non-constant form then has the same leading power of $t$ at the first and third states, with twice the leading coefficient at the third.
Thus these states belong to the same fixed region for all sufficiently large $t$.
The middle state must also belong to it by the ordering.

Write $a$ for the local rate and $f_i, g_i$ for the values of the two forms at state $i$, numbering from zero.
We have
\[
    g_2 \ge a g_1 \ge a^2 g_0,\qquad
    f_2 \le a f_1 - g_1 \le a^2 f_0 - 2 a g_0 .
\]
The form $f$ cannot be constant, since then $g$ would be bounded on these initial states and hence constant, forcing $a = 1$ and contradicting descent.
Consequently $f_2/f_0$ tends to $2$, giving $a^2 \ge 2$.
Now $g$ cannot be constant either, so $g_2/g_0$ tends to $2$ and $a^2 \le 2$.
It follows that $a = \sqrt{2}$ and both $f_1/f_0$ and $g_1/g_0$ tend to $\sqrt{2}$.
For a form with rational coefficients such a finite limit would be rational, since the states are polynomials in $t$ with rational coefficients.
Thus both forms require irrational coefficients, even if the tests may use arbitrary real coefficients.

\section{Termination over the rationals}\label{sec:rationals}

Suppose that both the coefficients of $K$ and the states of a run are required to be rational.
We give a geometric proof of decidability over $\Q$ and show how to certify termination using rankings of real loops.
For the complexity of this problem see~\cite{WangTan2026,ZhaoZhaoGan2026}.

\subsection{Relatively open recurrent sets}\label{sec:rational-alternative}

Call an affine space \emph{rational} if it is defined by rational affine equations.
In what follows $\mathcal{D}_\infty$ always refers to real runs.
For an affine space $F$ write $K|_F$ for the restriction of $K$ to transitions with both endpoints in $F$.

\begin{lemma}\label{lem:rational-interior}
The following are equivalent.
\begin{enumerate}
  \item $K$ has an infinite rational run.
  \item For some rational affine space $F$, a transition of $K|_F$ has target in the interior of $\mathcal{D}_\infty(K|_F)$ relative to $F$.
  \item There exists a non-empty recurrent set for $K$ which is open relative to a rational affine space.
\end{enumerate}
\end{lemma}

\begin{proof}
Given an infinite rational run, discard a prefix so that every further tail has the same affine hull $F$.
Then $F$ is rational.
Average finitely many transitions of the remaining run whose targets affinely span $F$.
The average target lies in the interior relative to $F$ of their convex hull, which is contained in $\mathcal{D}_\infty(K|_F)$.

Now suppose that the second condition holds.
Let $P = \mathcal{D}_\infty(K|_F)$ and write $C$ for its interior relative to $F$.
Choose $(u, v) \in K|_F$ with $v \in C$.
We claim that $C$ is recurrent for $K$.
Indeed, $u \in P$, so every $x \in C$ can be written as $\varepsilon u + (1 - \varepsilon)y$ for some $y \in P$ and sufficiently small $\varepsilon > 0$.
Choose a successor $y' \in P$ of $y$.
Then $\varepsilon v + (1 - \varepsilon)y'$ is a successor of $x$ in $C$ by convexity of $K$ and $P$.

Finally, let $C$ be a non-empty recurrent set for $K$ open relative to a rational affine space $F$.
Since rational points are dense in $F$, we can choose a rational point $x \in C$.
The rational polyhedron $\{x' \in F \colon (x, x') \in K\}$ meets $C$.
Since its rational points are dense in it, we can choose a rational successor in $C$ and continue indefinitely.
\end{proof}

How do we find $F$?
As in the proof over the reals, we reduce the dimension.
Here it suffices to find one rational equation at a time.

\begin{lemma}\label{lem:rational-alternative}
Suppose $K$ has an infinite real run.
We can effectively find either a rational affine space as in \Cref{lem:rational-interior}, or a non-trivial rational affine equation satisfied eventually on every infinite rational run.
\end{lemma}

We allow an inconsistent equation, in which case no infinite rational run exists.

\begin{theorem}\label{thm:rationals}
Termination of linear constraint loops over the rationals is decidable.
\end{theorem}

\begin{proof}
Test for an infinite real run using \Cref{thm:main}.
If none exists we are done.
Otherwise apply \Cref{lem:rational-alternative}.
In the first case apply \Cref{lem:rational-interior}.
In the second case restrict both endpoints to the solution set of the equation.
Every infinite rational run has a tail in this restriction, and every run of the restriction is a run of $K$.
If the equation is inconsistent, the loop terminates over $\Q$.
Otherwise choose rational affine coordinates on its solution set and repeat in smaller dimension.
\end{proof}

\subsection{Inequalities which are eventually tight}\label{sec:rational-slacks}

We now prove \Cref{lem:rational-alternative}.
Suppose throughout that $K$ has an infinite real run.
Homogenise $K$ by adjoining a coordinate $h$ and write $X = (x, h)$.
Let $\ell(X, X') = M X + N X'$ be the column consisting of $A x + B x' - c h$, $h' - h$, $h - h'$ and $h$.
Write $S$ for the cone relation given by $\ell(X, X') \ge 0$.
Thus the runs of $K$ are precisely the runs of $S$ with last coordinate one.

Recall the question in \Cref{sec:scaling}.
Which inequalities can we satisfy with slack at least $b^n$ at step $n$ for all $n$?
We now allow arbitrary $b > 0$, including $b < 1$.
For a set $I$ of rows consider the real loop
\begin{equation}\label{eq:rational-test}
   P_b(I) = \biggl\{(X, X') \colon \ell(X, b X') \ge 0,\
                   \sum_{i \in I} \ell_i(X, b X') \ge 1\biggr\}.
\end{equation}
Write $I_{\ge b}$ for the rows $i$ for which $P_b(\{i\})$ terminates.
These are precisely the rows that are tight on every regular $S$-run with all rates at least $b$.
Indeed, if $i \notin I_{\ge b}$, multiply the $n$th state of a regular run of $P_b(\{i\})$ given by \Cref{thm:regular-runs} by $b^n$.
This gives a regular $S$-run with all rates at least $b$ and slack at least $b^n$ in row $i$.
Conversely, on a regular $S$-run with all rates at least $b$ a non-zero slack eventually dominates a positive multiple of $b^n$.
Taking a tail, rescaling by a constant and dividing the $n$th state by $b^n$ gives a run of the corresponding test.
In particular $P_b(I_{\ge b})$ terminates, since otherwise the same argument would give a non-zero slack in some row of $I_{\ge b}$.

Let $Z = \bigcap_{b > 0} I_{\ge b}$.
Thus $Z$ consists of the rows which are tight on every regular $S$-run.
We can compute $Z$ by leaving $b$ free in~\eqref{eq:quadratic} for each singleton test and applying real quantifier elimination.

What can we say about these rows on an arbitrary infinite run?

\begin{lemma}\label{lem:rational-tight}
On every infinite $S$-run the rows in $Z$ are tight from step $d + 1$ onwards.
\end{lemma}

\begin{proof}
We may assume that some row in $Z$ can be strict on a transition of $S$.
We seek a linear form $f$ and $t > 0$ such that $f(X') \ge t f(X)$ on $S$, with equality precisely when all rows in $Z$ are tight.
We shall then show that $f$ vanishes on a tail of every infinite run.

Adding one regular $S$-run for each row outside $Z$, we obtain a regular $S$-run with slack at least $\delta^n$ in every such row for some common $\delta > 0$.
For $0 < z < \delta$ we claim that
\[
   \ell_Z(v, z v) \ge 0 \quad\Longrightarrow\quad \ell_Z(v, z v) = 0 .
\]
Indeed, otherwise add $\seq{z^n v}$ to this run.
On a tail all rows remain feasible and some row in $Z$ is strict, contradicting the definition of $Z$.

Separating the image of $v \mapsto \ell_Z(v, z v)$ from the unit simplex gives a row positive on $Z$ and zero elsewhere which annihilates $\ell(v, z v)$ for every $v$.
We claim that for all sufficiently small positive $z$ we can use the same row polynomial $p(z)$ of degree at most $d + 1$ with rational coefficients.

Fix $i \in Z$.
For each rational $z$ between $0$ and $\delta$ consider the polytope of non-negative rows supported on $Z$ with sum one which annihilate $\ell(v, z v)$ for every $v$.
By the preceding paragraph some vertex has positive $i$th entry.
Choose such vertices along a sequence of $z$ tending to zero and pass to a subsequence on which their support $J$ is fixed.
As in the proof of \Cref{thm:short-lists}, interpolate multiples of the vertices at $d + 2$ distinct points of this subsequence.
This gives a non-zero row polynomial of degree at most $d + 1$ supported on $J$ which annihilates $\ell(v, z v)$ identically.
We can take the coefficients to be rational since the vertices are rational.
On $J$ the dependence is unique up to scaling, so at all but finitely many points of the subsequence our row is a non-zero multiple of the chosen vertex.
Since its entries have constant signs for all sufficiently small positive $z$, we can choose the sign of the row to make it positive on $J$.
Summing over $i \in Z$ gives the required $p(z)$.

We can find such a polynomial by prescribing the lowest non-zero power in each entry on $Z$ and requiring its coefficient to be positive.
Each choice gives a rational system of linear equalities and inequalities.

Let $f_z(X) = p(z) N X$.
Since $p(z) M = -z p(z) N$, the degree of $f_z$ in $z$ is at most $d$ and we have identically
\begin{equation}\label{eq:rational-propagation}
   f_z(X') = z f_z(X) + p(z) \ell(X, X') .
\end{equation}
On a regular $S$-run the last summand vanishes.
Writing $l = d + 1$, we obtain $f_z(X_l) = z^l f_z(X_0)$, whence $f_z(X_0) = 0$ by the degree bound.

What happens on a finite $S$-path $X_0, \ldots, X_l$?
For all sufficiently small positive $z$ we have $f_z(X_l) \ge z^l f_z(X_0)$ by~\eqref{eq:rational-propagation}.
Since $f_z(X_l)$ has degree less than $l$, it must be non-negative for all sufficiently small positive $z$.
The cone of such paths is polyhedral and hence finitely generated.
Applying this argument to its generators, we can choose a single rational $t > 0$ such that $p(t)$ is positive on $Z$ and $f_t(X_l) \ge 0$ on every such path.

Write $f = f_t$.
We claim that the real loop
\begin{equation}\label{eq:rational-positive}
   \ell(X, t X') \ge 0, \qquad f(X) \ge 1
\end{equation}
terminates.
Otherwise by \Cref{thm:regular-runs} it has a regular run $\seq{Y_n}$.
Then $\seq{t^n Y_n}$ is a regular $S$-run with $f(Y_0) \ge 1$, a contradiction.

Now let $\seq{X_n}$ be any infinite $S$-run.
If $f(X_m) > 0$, then $f(X_{m + n}) \ge t^n f(X_m)$, so dividing $X_{m + n}$ by $t^n f(X_m)$ gives a run of~\eqref{eq:rational-positive}.
Thus $f(X_n) \le 0$ for all $n$, and equality holds for $n \ge l$ by the finite path argument.
Since $p(t)$ is positive on $Z$, the result follows from~\eqref{eq:rational-propagation}.
\end{proof}

\emph{First certificate.}
If some row in $Z$ can be strict on $S$, then $f$ is non-zero by~\eqref{eq:rational-propagation}.
Thus we can restrict to the rational affine equation $f((x, 1)) = 0$.
To certify the restriction, give $f$, $t$ and a ranking of~\eqref{eq:rational-positive}.
Check that $f(X') \ge t f(X)$ on $S$ and that $f$ is non-negative at the end of every $S$-path of length $l = d + 1$.
The last paragraph of the proof then applies.

\subsection{The deterministic quotient}\label{sec:rational-equation}

We can now assume that the rows in $Z$ are tight on every transition of $S$.
For any $I$ write $R_I = \{(X, X') \colon \ell_I(X, X') = 0\}$, dropping the other constraints.
By \Cref{lem:linear-domain}, $\mathcal{D}_\infty(R_Z) = \mathcal{D}_{d + 1}(R_Z)$.
If this is a proper subspace, choose a non-zero rational linear form vanishing on it.
We obtain a rational affine equation satisfied at the start of every $K$-path of length $d + 1$, which we can check by linear inequalities alone.
We may therefore assume that every state has an $R_Z$-successor.

Which part of the state is determined by the equations on $Z$?
Let $E$ be the subspace of states reachable from zero in $d + 1$ steps of $R_Z$.
The subspaces reachable from zero form an increasing sequence which stabilises by step $d + 1$, so $R_Z(E) = E$.
Moreover, every $e \in E$ can reach zero in $d + 1$ steps in $E$.
Indeed, follow any path of this length from $e$ and subtract a path of the same length from zero to its endpoint.

Let $\pi$ be the orthogonal projection onto $E^\perp$.
Since $R_Z(E) = E$, two states differing by a vector in $E$ have successors differing by a vector in $E$.
Thus $R_Z / E$ is the graph of a linear map $T$.
In particular, $\pi(X') = T(\pi(X))$ on $R_Z$.

We shall use the growth of the slacks to find an equation on this quotient.
For $b > 0$ write $V_b = \mathcal{D}_\infty(R_{I_{\ge b}})$.
Recall that $P_b(I_{\ge b})$ terminates.

\begin{lemma}\label{lem:rational-growth}
Let $L$ be a real or complex linear form vanishing on $V_b$.
There exists no $S$-run $\seq{X_n}$ satisfying $|L(X_n)| \ge \delta b^n$ for some $\delta > 0$ and every $n$.
\end{lemma}

\begin{proof}
By \Cref{lem:linear-domain}, $V_b = \mathcal{D}_{d + 1}(R_{I_{\ge b}})$.
Thus $L(X_0)$ vanishes on the kernel of the corresponding system of $d + 1$ successive equations.
It is therefore a linear combination of the left-hand sides of these equations, so there exist rows $w_0, \ldots, w_d$ supported on $I_{\ge b}$ such that identically
\begin{equation}\label{eq:rational-observation}
    L(X_0) = \sum_{j = 0}^d w_j \ell(X_j, X_{j + 1}) .
\end{equation}
Suppose such a run exists.
Choose $C > 0$ bounding the absolute values of all entries of the $w_j$.
Since the slacks are non-negative,
\[
   \delta b^n \le C \sum_{j = 0}^d \sum_{i \in I_{\ge b}} \ell_i(X_{n + j}, X_{n + j + 1}) .
\]
Consequently $Y_n = (C/\delta) b^{-n} \sum_{j = 0}^d X_{n + j}$ defines a run of $P_b(I_{\ge b})$, a contradiction.
\end{proof}

Which values of $b$ do we need to test?
List the distinct non-zero moduli of the eigenvalues of $T$ in increasing order.
Choose one rational number $b$ strictly between each pair of consecutive values.
If the list has at most one element, no tests are needed.
For each test value $b$ let
\[
   W_b = \pi(V_b).
\]
Since $Z \subseteq I_{\ge b}$, every state in $V_b$ has an $R_Z$-successor in $V_b$.
Thus $W_b$ is $T$-invariant.
Write $T_b$ for the map induced by $T$ on the quotient by $W_b$ and $\pi_b$ for $\pi$ followed by this second projection.
Note that $b$ merely selects a subset of the rational rows of $\ell$.
Since $E$ is rational, orthogonal projection onto $E^\perp$ has a rational matrix in the ambient coordinates.
It follows that $W_b$ is rational and that both $T$ and $T_b$ have rational matrices in rational coordinates.

Every eigenvalue of $T_b$ is an eigenvalue of $T$, so none has modulus $b$.
We shall use this strict separation in \Cref{sec:rational-rankings}.

Suppose that for some test value $b$ the map $T_b$ has an eigenvalue $\lambda$ with $|\lambda| > b$.
Choose a non-zero left eigenvector $w$ with algebraic entries and write $L(X) = w \pi_b(X)$.
Then $L$ vanishes on $V_b$ and
\begin{equation}\label{eq:rational-eigenform}
   L(X') = \lambda L(X)
\end{equation}
on $R_Z$ and hence on $S$.
By \Cref{lem:rational-growth}, $L$ vanishes on every infinite $S$-run.

How do we obtain a rational equation from $L((x, 1)) = 0$?
Expand the coefficients of $L$ in a rational basis of a number field containing them.
At rational points the equation holds if and only if the coefficient of each basis element is zero.
Since $L$ is non-zero, at least one of the resulting rational affine equations is non-trivial.
This gives the second alternative of \Cref{lem:rational-alternative}.

\emph{Second certificate.}
Give a non-zero $L$, the numbers $\lambda$, $b$, a set $I$ of rows and rows $w_0, \ldots, w_d$ supported on $I$.
Check~\eqref{eq:rational-eigenform} on $S$, the identity~\eqref{eq:rational-observation} and the inequality $|\lambda| > b > 0$.
It remains to give a ranking of $P_b(I)$.
Indeed, the proof of \Cref{lem:rational-growth} applies to any $I$ for which~\eqref{eq:rational-observation} holds and $P_b(I)$ terminates.
We can take $b$ rational and all other coefficients algebraic, checking real and imaginary parts separately.

\subsection{Constructing a recurrent set}\label{sec:rational-perturbations}

It remains to consider the case in which, for each $b$ tested above, every eigenvalue of $T_b$ has modulus strictly less than $b$.
We construct a regular $S$-run with last coordinate one and a rational space of directions in which we can perturb it.
The difficulty is that the effect of a small change in the initial state may grow faster than the slack in some inequality.

Start with a regular $K$-run and adjoin last coordinate one.
For each $b$ tested above and each row outside $I_{\ge b}$, add a regular $S$-run with slack at least $b^n$ in this row.
For each row outside $Z$ also add a regular $S$-run with slack at least $t^n$ in this row for some $t > 0$.
Divide by the constant positive last coordinate.
The rows in $Z$ are tight and all other rows are strict.
The lower bounds on the slacks continue to hold up to positive constant factors.

Combine terms of equal rate and consider one term $Y_n = \rho^n p(n)$.
By linear independence of exponential polynomials of distinct positive rates, each term separately satisfies the equations on $Z$.
Thus
\[
     \pi(Y_{n + 1}) = T(\pi(Y_n)).
\]
Suppose that $\seq{\pi(Y_n)}$ is non-zero.
Comparing leading coefficients, we see that $\rho$ is an eigenvalue of $T$.
In particular $\rho$ is algebraic.

We would like to perturb this term using a linear recurrence with rational coefficients.
Any such recurrence having $\rho$ as a characteristic root also has every algebraic conjugate of $\rho$ as a root.
What if one of these conjugates has modulus greater than $\rho$?
We show that we can remove the corresponding term from the quotient run using \Cref{sec:quotient-construction} (see also~\cite[Appendix~A.3]{ZhaoZhaoGan2026}).

Let $\lambda$ be such a conjugate.
Since $T$ is rational, both $\rho$ and $\lambda$ are eigenvalues of $T$.
Choose one of our test values $b$ with $\rho < b < |\lambda|$.
We claim that $\pi(Y_n) \in W_b$ for every $n$.
Indeed, otherwise $\seq{\pi_b(Y_n)}$ is a non-zero run of $T_b$ of rate $\rho$.
Comparing leading coefficients as above, $\rho$ is an eigenvalue of $T_b$.
But $T_b$ is rational, so it would also have the eigenvalue $\lambda$, a contradiction.

Restrict $R_{I_{\ge b}}$ to $V_b$ and quotient by $E \cap V_b$.
Identifying the quotient space with $W_b$ via $\pi$, the quotient relation is the graph of the restriction of $T$ to $W_b$.
Indeed, each $v \in V_b$ has a successor $v' \in V_b$ and every such successor satisfies $\pi(v') = T(\pi(v))$.
In particular, if $v \in E \cap V_b$, then $v' \in E \cap V_b$.

We can therefore apply \Cref{thm:controlled-lifting} to lift $\seq{\pi(Y_n)}$ to a run $\seq{Z_n}$ of $R_{I_{\ge b}}$ of rate $\rho$.
Since the relation is linear, we can take the constant in~\eqref{eq:affine-transition-representatives} to be zero, so the lift introduces no additional rate $1$.
Subtract $\seq{Z_n}$ from the complete run.
The slacks in $I_{\ge b}$ are unchanged, and in every other row the change is $o(b^n)$.
The last coordinate of $Z_n$ is constant and hence zero since $\rho \ne 1$.
We have thus replaced $Y_n$ by $Y_n - Z_n \in E$ without changing the leading term of any non-zero slack.

Make this correction for every term with non-zero projection whose rate has a conjugate of strictly larger modulus.
Taking a common tail gives an $S$-run $\seq{X_n}$ with the same strict rows as before.
Every term of this run either takes values in $E$ or has a rate $\rho$ all of whose conjugates have modulus at most $\rho$.

Consider a term $Y_n = \rho^n p(n)$ with non-zero projection in this new run.
How do we perturb it without violating any of the inequalities?
Let $P_\rho$ be the minimal polynomial of $\rho$ over $\Q$ and write $\sigma_i(Y)$ for the sequence $\seq{\ell_i(Y_n, Y_{n + 1})}$.
Let $e_i$ be the degree of the polynomial factor in this sequence, taking $e_i = -1$ if the sequence is zero.
Write $\tau$ for the shift on sequences and set $l = \deg(p) + 1$.
Consider all vector sequences $U$ satisfying the following equations, where the second is imposed for each row $i$.
\begin{equation}\label{eq:rational-recurrences}
    (P_\rho(\tau))^l(U) = 0, \qquad
    (P_\rho(\tau))^{e_i + 1}(\sigma_i(U)) = 0 .
\end{equation}
In particular, a zero slack in $Y$ must remain zero in $U$.
Since $P_\rho(\rho) = 0$, the sequence $Y$ is itself a solution.

Let $U_\rho$ be the space of initial values of solutions of~\eqref{eq:rational-recurrences}.
This is a computable rational subspace.
Indeed, the first recurrence determines the sequence from its first $l \deg(P_\rho)$ values.
The left-hand sides of the remaining equations satisfy the same recurrence, so it suffices to set their first $l \deg(P_\rho)$ values to zero.
By shift invariance every subsequent state also lies in $U_\rho$.

Every root of $P_\rho$ is simple and has modulus at most $\rho$.
Consequently, for each $i$ with $e_i \ge 0$,
\[
   |\ell_i(U_n, U_{n + 1})| = O\bigl(\rho^n (1 + n)^{e_i}\bigr).
\]
The right-hand side is bounded by a constant times the $i$th slack of the complete run on a tail.
Indeed, terms of equal rate were combined, and the leading coefficient of the complete slack is positive.
The same bound holds if we shift the complete run by one step.

Let $U_* = E + \sum_\rho U_\rho$, summing over the terms with non-zero projection.
This rational space contains all the $X_n$.
Each direction in $U_*$ is the initial state of a sequence $\seq{U_n}$ in $U_*$ whose slacks satisfy, for some $C > 0$ and every $n$,
\begin{equation}\label{eq:rational-room}
   |\ell_i(U_n, U_{n + 1})| \le C \ell_i(X_{n + 1}, X_{n + 2})
\end{equation}
in every row $i$.
For $U_\rho$ this follows from the preceding estimates, increasing $C$ to cover a finite prefix since the rows outside $Z$ are strict and those in $Z$ vanish identically.
For $E$ use a path in $R_Z$ to zero followed by zeros.
For sums of directions take the corresponding sums of sequences.

Write $h(X)$ for the last coordinate of $X$ and let
\[
    F = \{x \colon (x, 1) \in U_*\}.
\]
Choose a basis of $U_* \cap \ker(h)$ and corresponding sequences $\seq{U_n^{(j)}}$ as in~\eqref{eq:rational-room}.
Each sequence has last coordinate zero since the equations for $h' = h$ belong to $Z$.
For all sufficiently small $\varepsilon_j$ of either sign the states
\[
    X_{n + 1} + \sum_j \varepsilon_j U_n^{(j)}
\]
therefore form an $S$-run in $U_*$ with last coordinate one.
Writing $X_n = (x_n, 1)$, we see that $x_1$ is interior to $\mathcal{D}_\infty(K|_F)$ relative to $F$.
The transition $(x_0, x_1)$ gives the first alternative of \Cref{lem:rational-alternative}.

The construction is effective.
To find a regular run of $K$ or of any test $P_b(\{i\})$, use \Cref{cor:order} to bound its order by one more than the state dimension.
For each possible list of degrees, order the unknown rates and require them to be at least one.
In each slack, after combining equal rates, require either that all coefficients vanish or that the leading coefficient at the largest contributing rate be positive.
These are polynomial conditions on finitely many unknowns, so real quantifier elimination supplies algebraic solutions whenever the loop has an infinite run.
For a row outside $Z$ we may take a rational $t > 0$, since decreasing $t$ preserves non-termination of the singleton test.
The lifts are obtained by linear algebra and we may take a common tail throughout.
This completes the proof of \Cref{lem:rational-alternative}.
\hfill\qedsymbol

\begin{theorem}\label{thm:rational-certificates}
Termination over $\Q$ can be certified using at most $d + 1$ rankings of real loops as in \Cref{thm:ranking}, together with linear algebra and linear inequalities over the real algebraic numbers.
\end{theorem}

\begin{proof}
Follow the proof of \Cref{thm:rationals}.
If the current loop terminates over $\R$, give a ranking of this loop.
Otherwise certify the restriction to a rational affine equation as in \Cref{sec:rational-slacks,sec:rational-equation}.
Each restriction uses at most one ranking, and each ranking can be checked as in \Cref{sec:ranking-trees}.
At most $d$ restrictions lower the dimension, and the final step uses at most one more ranking.
\end{proof}

\section{Ranking functions over the rationals}\label{sec:rational-rankings}

We now pass from the auxiliary rankings of \Cref{thm:rational-certificates} to a ranking of $K$ itself.
Recall that over $\Q$ we allow Boolean combinations of affine inequalities to define regions and consider only rational transitions.

\begin{theorem}\label{thm:rational-ranking}
A linear constraint loop $K$ with rational coefficients terminates over $\Q$ if and only if $\Q^d$ admits a finite ordered partition with the following property.
On each region there exist affine forms $f, g_1, \ldots, g_n$ such that $f \ge 0$, $\max_j g_j > 0$ and
\begin{equation}\label{eq:affine-quotient}
    \frac{f(x)}{\max\{g_1(x), \ldots, g_n(x)\}}
\end{equation}
decreases by at least one on every internal transition.
All coefficients can be taken to be real algebraic.
\end{theorem}

Why do we need several pieces in a region?
For integers $a, b \ge 3$ consider the loop
\begin{equation}\label{eq:triangle-loop}
    x \ge y \ge 1, \qquad x' = (a - 2)x + b y, \qquad y' = b x - (a + 2)y .
\end{equation}
We claim that this loop has an infinite rational run if and only if $a$ and $b$ are the legs of a right-angled triangle with integer hypotenuse.

Write $c = \sqrt{a^2 + b^2}$, $\rho = c - 2$ and $r = c + 2$.
Then $\seq{\rho^n (a + c, b)}$ is an infinite real run, which is rational if $c$ is an integer.
Otherwise let
\[
   U(x, y) = (a + c)x + b y, \qquad V(x, y) = b x - (a + c)y .
\]
We have $U' = \rho U$ and $V' = -r V$.
Since $x \ge y \ge 1$ and $c$ is irrational, $U > |V| > 0$ at every rational point of the guard.
Thus on every transition within the guard
\[
    \frac{r U}{4 |V|} - \frac{r U'}{4 |V'|} = \frac{U}{|V|} > 1 .
\]
Take the guard as the first region and its complement as the second.
Since $V$ changes sign at every step, the two forms $V$ and $-V$ take turns attaining the maximum in $|V| = \max\{V, -V\}$.

The reverse implication of \Cref{thm:rational-ranking} follows by taking integer parts as in \Cref{sec:overview}.

\subsection{Removing the lower bound on a slack}

In both~\eqref{eq:rational-test} and~\eqref{eq:rational-positive} we require a linear form to have value at least one.
What remains of the ranking if we only require the form to be non-negative?

For $\beta > 0$ and a linear form $u$ on pairs of states, consider the real loop
\[
    P = \{(X, X') \colon \ell(X, \beta X') \ge 0,\ u(X, \beta X') \ge 1\}.
\]
Write $S_u$ for the restriction of $S$ to transitions satisfying $u(X, X') \ge 0$.

\begin{lemma}\label{lem:homogeneous-comparisons}
If $P$ terminates, then $\R^{d + 1}$ admits a finite partition by homogeneous linear inequalities, ordered for $S_u$.
On each region except possibly one there exist linear forms $p \ge 0$, $q > 0$ and a number $r > 0$ such that on internal transitions
\begin{equation}\label{eq:linear-descent}
    q(X') \ge r q(X), \qquad p(X') \le r \bigl(p(X) - q(X)\bigr) .
\end{equation}
On the exceptional region we can choose a linear form $p \ge 0$ such that on internal transitions
\begin{equation}\label{eq:slack-descent}
     p(X') \le \beta \bigl(p(X) - u(X, X')\bigr) .
\end{equation}
\end{lemma}

\begin{proof}
Take multiplier lists for $P$ by \Cref{thm:alternative} and repeat the construction of \Cref{sec:choosing-regions}.
The only non-zero entry of the right-hand side is the one in the last row.
We take all the constants $\kappa_j, e_j$ for $j \ge 0$ to be zero and test for strict positivity instead of testing for a value of at least one.

Let $(X, X') \in S_u$.
We apply the multipliers to $(X, X'/\beta)$.
The left-hand sides are $\ell(X, X')$ and $u(X, X')$, all non-negative, although the last need not be at least one.
Thus the reverse forms at an endpoint $a > 1$ satisfy
\[
    G^a_j(X')/\beta \ge a G^a_j(X) - G^a_{j - 1}(X) .
\]
Choose the largest such endpoint with some $G^a_j(X) > 0$ and then the least such $j$.
For $F_{-1} = G^a_j$ we have $F_{-1}(X') \ge a \beta F_{-1}(X)$.
Consequently the endpoint can only increase, and at a fixed endpoint the index can only decrease.
If all tests fail take $a = 1$.

For the forward forms we obtain
\[
    F_j(X')/\beta \ge a F_j(X) + F_{j - 1}(X)
\]
except when $a = 1$ and $j = 0$.
In this case the multiplier of the last row in $Z_0$ is at least one, by the choice of $M$ in \Cref{sec:choosing-regions}, so
\[
    F_0(X')/\beta \ge F_0(X) + u(X, X') .
\]
The last forward form equals the last reverse form at the next endpoint, or is identically zero on the last interval.
It is therefore non-positive on the chosen region.

Take the least $i \ge 0$ with $F_i(X) \le 0$.
All preceding positive forms remain positive, so this gives an ordered refinement as in \Cref{sec:ranking}.
If $a = 1$ and $i = 0$, take $p = -F_0$ to obtain~\eqref{eq:slack-descent}.
In all other cases $p = -a F_i$, $q = F_{i - 1}$ and $r = a \beta$ give~\eqref{eq:linear-descent}.
\end{proof}

\subsection{Constructing the ranking function}

Suppose $K$ terminates over $\Q$.
Following the proof of \Cref{thm:rational-certificates}, we argue by induction on the dimension.
Identifying $x$ with $X = (x, 1)$, we seek $p \ge 0$ affine and $q > 0$ a maximum of finitely many affine forms satisfying~\eqref{eq:linear-descent} on each region.
These inequalities imply that $p/q$ decreases by at least one.
If $K$ terminates over $\R$, take $p = r f$ and $q = g$ in \Cref{thm:ranking}.
This covers dimension zero.

We shall use the following observation.
Within a region place first the states starting a path of length $l$ in the region, followed by the remaining states in decreasing order of maximum path length.
Since prepending a transition increases the length by one, this is an ordered refinement and each of the latter classes has no internal transition.
On these classes take $p = 0$ and $q = 1$.
Similarly we can order states with bounded past by increasing maximum length of a path ending there.
In these tests we use real paths satisfying the defining inequalities of the region and restrict the resulting sets to rational points.
Eliminating the intermediate states gives Boolean combinations of affine inequalities.

If an equation is forced at the start of every path of length $l$, apply this observation to $K$.
On $\mathcal{D}_l(K) \cap \Q^d$ use the ranking obtained by induction on the rational affine space defined by the equation.
Here and below we omit empty regions and use rational affine coordinates on the space to which we restrict.

\emph{First certificate.}
Order the states according as $f(X) < 0$, $f(X) = 0$ or $f(X) > 0$.
This order is respected since $f(X') \ge t f(X)$.
In the first case the past has length less than $l$, and in the second we use induction.
In the third case apply \Cref{lem:homogeneous-comparisons} with $\beta = t$ and $u(X, X') = f(X)$.
Every transition from such a state belongs to $S_u$.
Even on the exceptional region we obtain~\eqref{eq:linear-descent}, by taking $q = f$ and $r = t$.

\emph{Second certificate.}
We have $L(X') = \lambda L(X)$ with $|\lambda| > b > 0$.
Thus no transition goes between the sets $L(X) = 0$ and $L(X) \ne 0$ in either direction.
On the former we use induction, expanding $L(X) = 0$ into rational affine equations as in \Cref{sec:rational-equation}.
On the latter apply \Cref{lem:homogeneous-comparisons} with $\beta = b$ and
\[
     u(X, X') = \sum_{i \in I} \ell_i(X, X') .
\]
Here $S_u = S$.
It remains to rank the exceptional region.
As above, we need only consider the subset $C_*$ of states admitting $d + 1$ further transitions within it.

Which quantity should we use as denominator?
By~\eqref{eq:slack-descent} we have $p(X') \le b p(X)$, whereas $|L(X')| = |\lambda| |L(X)|$.
Thus $p(X)/|L(X)|$ decreases by a factor of at least $|\lambda|/b > 1$.
To obtain a decrease by a fixed amount we need a positive lower bound on this quotient.

For $x \in C_*$ choose a real path $X = X_0, \ldots, X_{d + 1}$ in the exceptional region.
Summing~\eqref{eq:slack-descent} after scaling gives
\[
   \sum_{j = 0}^d b^{-j} u(X_j, X_{j + 1}) \le p(X) .
\]
Let $C > 0$ bound the absolute values of the entries of the rows $w_j$ in~\eqref{eq:rational-observation}.
Since these rows are supported on $I$, we obtain
\begin{equation}\label{eq:gap-bound}
   |L(X)| \le C \sum_{j = 0}^d u(X_j, X_{j + 1})
            \le C \max\{1, b^d\} p(X) .
\end{equation}

For real $L$ we have $|L| = \max\{L, -L\}$.
What if $L$ is complex?
It is here that we use the strict inequality $b < |\lambda|$ obtained in \Cref{sec:rational-equation}.
Choose a rational number $r$ with $b < r < |\lambda|$.
Identifying the complex plane with $\R^2$, we can choose finitely many unit vectors $v_1, \ldots, v_n$ such that
\[
    \frac{r}{|\lambda|} |z| \le \max_j \langle v_j, z \rangle \le |z|
\]
for every complex number $z$.
Indeed, take the vertices of a regular polygon inscribed in the unit circle, with one vertex at $1$ and sufficiently many sides.
We may therefore take the $v_j$ to have algebraic coordinates.

Let $q(X) = \max_j \langle v_j, L(X) \rangle$.
Then
\[
    q(X') \ge \frac{r}{|\lambda|} |L(X')| = r |L(X)| \ge r q(X) .
\]
By~\eqref{eq:gap-bound} we can choose $A > 0$ large enough that $r |L(X)| \le (r - b) A p(X)$ throughout $C_*$.
It follows that
\[
     A p(X') \le b A p(X) \le r \bigl(A p(X) - q(X)\bigr) .
\]
Thus $A p$ and $q$ satisfy~\eqref{eq:linear-descent} irrespective of which forms attain the maximum at $X$ and $X'$.

For algebraic input the multiplier lists in \Cref{lem:homogeneous-comparisons} can be chosen algebraic, since for fixed lengths their defining conditions are polynomial.
All subsequent choices can likewise be made over the real algebraic numbers.
This proves \Cref{thm:rational-ranking}.\hfill\qedsymbol

How do we check~\eqref{eq:linear-descent}?
Distinguish the forms attaining the maximum at the two endpoints independently.
A counterexample is specified by affine tests with algebraic coefficients.
Split these tests according to sign and expand the equations into rational ones as in \Cref{sec:rational-equation}.
The strict inequalities define a relatively open subset of a rational affine space.
By density of rational points we can thus check feasibility by linear programming over the reals.

\subsection{A single quotient on each region}

Can we dispense with the maximum in~\eqref{eq:affine-quotient}?

\begin{theorem}\label{thm:quadratic-ranking}
\Cref{thm:rational-ranking} remains true if we replace~\eqref{eq:affine-quotient} on each region by
\[
     \frac{f(x)^2}{g_1(x)^2 + g_2(x)^2},
\]
where $f, g_1, g_2$ are affine and $g_1, g_2$ have no common zero on the region.
\end{theorem}

\begin{proof}
We use the same partition as in the proof of \Cref{thm:rational-ranking}.
The only place where we needed a maximum of several forms was on $C_*$ in the second certificate.
There we can simply take $q(X) = |L(X)|$, omitting the approximation by a polygon.
The two inequalities~\eqref{eq:linear-descent} still hold with the same numerator $A p$ and the same $r$.

Thus on every region we have a quotient $p/q$ satisfying~\eqref{eq:linear-descent}, with $p$ affine and $q$ either affine or the absolute value of a complex affine form.
Let $P = p^2$ and $Q = q^2$.
Taking real and imaginary parts gives the required form of $Q$.
Since $p \ge q$ at the source of an internal transition, $(p - q)^2 \le p^2 - q^2$, whence
\begin{equation}\label{eq:quadratic-descent}
     Q(x') \ge r^2 Q(x), \qquad P(x') \le r^2 \bigl(P(x) - Q(x)\bigr) .
\end{equation}
Consequently $P/Q$ decreases by at least one.
The reverse implication follows as before.
\end{proof}

For~\eqref{eq:triangle-loop} with $c$ irrational we simply square $r U/(4 |V|)$.

\subsection{How many pieces are needed?}\label{sec:pieces}

In \Cref{thm:rational-ranking} we can take $n = 1$ in dimension one and $n \le 2$ in dimension two.
Indeed, only the second certificate calls for several pieces.
The loop to which we apply it has an infinite real run but no rational fixed point, and hence no real fixed point since the constraints are rational.
Thus the first two states of the run are distinct and, on adjoining last coordinate one, give two linearly independent vectors on which $L$ vanishes by \Cref{sec:rational-equation}.
This is impossible in dimension one since $L$ is non-zero.
In dimension two it follows that $L$ is a complex multiple of a real form, so that $|L| = \max\{g, -g\}$ for some real affine form $g$.

Could we make the two pieces $V > 0$ and $V < 0$ in~\eqref{eq:triangle-loop} into separate regions?
The sign changes at every step, whereas a run cannot return to a region it has left.

\begin{proposition}\label{prop:affine-denominator}
If $c$ is irrational, the loop~\eqref{eq:triangle-loop} admits no ranking as in \Cref{thm:rational-ranking} with a single positive affine denominator per region.
This holds even if we allow arbitrary regions and non-negative polynomial numerators.
\end{proposition}

\begin{proof}
Suppose we have such a ranking, with quotient $P_i/Q_i$ on $C_i$.
Consider the infinite real run $z_n = \rho^n (a + c, b)$.
Since both guard inequalities are strict along this run and the update is continuous, for every $N \ge 1$ we can choose a rational run of length $N$ whose $n$th state is within $1/N$ of $z_n$ for $0 \le n \le N$.
By passing to a diagonal subsequence we may assume that for each fixed $n$ the $n$th states eventually belong to a single region $C_{i_n}$.
The indices $i_n$ are non-decreasing, hence eventually constant, say equal to $i$.

Fix $n$ on this tail.
For every $j$ the states at positions $n, \ldots, n + j$ eventually all belong to $C_i$.
The quotient at position $n$ is therefore eventually at least $j$.
Since the numerator remains bounded, continuity gives $Q_i(z_n) = 0$.
Thus the affine form $Q_i$ vanishes on the line $b x = (a + c)y$ and is a multiple of $V$.
But then it cannot be positive at both ends of an internal transition of $C_i$.
\end{proof}

In the proof of \Cref{thm:rational-ranking} we approximated a circle by a polygon.
Can we avoid using polygons with many sides by taking more regions?

\begin{proposition}\label{prop:many-pieces}
Even for $d = 3$ and $k = 7$, a single region in \Cref{thm:rational-ranking} may require exponentially many pieces in the bit length of the loop.
\end{proposition}

\begin{proof}
For an integer $N \ge 3$ consider the linear recurrence with characteristic polynomial
\[
    p(z) = (z - N^2)^3 + N^2 (z - N^2) + N^2 .
\]
The loop takes $(x_n, x_{n + 1}, x_{n + 2})$ to $(x_{n + 1}, x_{n + 2}, x_{n + 3})$ subject to $x_n \ge 1$.
This gives three equations and one inequality of total bit length $O(\log N)$.
We show that some region requires more than $N$ pieces.

Write $\rho = N^2 - h$ for the unique real root of $p$, where $0 < h < 1$.
The other roots are $\lambda$ and $\overline\lambda$, where
\[
    \lambda = N^2 + h/2 + i \sqrt{N^2 + 3 h^2/4} = r e^{i\theta} .
\]
In particular $r > \rho > 1$.
Since $p$ has no integer root it is irreducible over $\Q$.
Thus $\theta/\pi$ is irrational, since an automorphism of the splitting field taking $\lambda$ to $\rho$ takes $\lambda/\overline\lambda$ to a number of modulus $\rho/r < 1$, which is impossible for a root of unity.

Let $R$ be rotation through $\theta$.
In suitable real coordinates $(u, z) \in \R \times \R^2$ we have $x_n = \rho^n u + r^n (R^n(z))_1$.
Thus the loop becomes
\[
    u + z_1 \ge 1, \qquad u' = \rho u, \qquad z' = r R(z) .
\]
For $z \ne 0$ the guard eventually fails by density of the rotation.
For $z = 0$ the initial triple is $u (1, \rho, \rho^2)$, which is irrational unless $u = 0$.
Thus the loop terminates over $\Q$.

Consider any ranking as in \Cref{thm:rational-ranking}.
Fix a unit vector $w$ and write $w_n = R^n(w)$.
For each positive integer $t$ choose an initial state, rational in the original coordinates, within $1/t$ of $(t, w)$ in the new coordinates.
For each fixed $n$ the first $n$ transitions are enabled for all sufficiently large $t$ and the state at time $n$ is $(t \rho^n, r^n w_n) + o(1)$.
As in the proof of \Cref{prop:affine-denominator}, we can pass to a subsequence of $t$ and choose a region such that, for each fixed $n$ on a tail, the state at time $n$ eventually belongs to this region and its quotient tends to infinity.

Write $f/G$ for this quotient, with $G$ the maximum of finitely many affine forms.
The largest coefficient of $u$ in these forms must be zero.
If it were negative then $G$ would eventually be negative, and if it were positive then $f/G$ would remain bounded.
Thus for fixed $n$ on the tail the denominator tends to
\[
    G_n = \max_j \bigl(r^n \langle v_j, w_n \rangle + c_j\bigr) ,
\]
where $\langle v_j, z \rangle + c_j$ are precisely the forms with zero coefficient of $u$.
Let $P$ be the convex hull of the $v_j$ and write $Q(z) = \max_j \langle v_j, z \rangle$.
Then $G_n = r^n Q(w_n) + O(1)$.

We have $G_n > 0$ for some $n$.
Indeed, if all $v_j$ vanish then the denominator is eventually a positive constant, and otherwise $Q$ is positive on an open arc visited infinitely often by the $w_n$.
Since $f/G$ tends to infinity at this $n$, the coefficient of $u$ in $f$ is positive.
Thus for every fixed $n$ on the tail the ratio of successive numerators tends to $\rho$.
Taking limits in $G(x') \ge \bigl(f(x')/f(x)\bigr) G(x)$ gives
\[
    G_{n + 1} \ge \rho G_n .
\]
In particular $\seq{G_n}$ is unbounded, so $P \ne \{0\}$.

Divide by $r^{n + 1}$ and let $n$ tend to infinity along a subsequence on which $w_n$ tends to a given unit vector $z$.
We obtain $Q(R(z)) \ge q Q(z)$, where $q = \rho/r$.
Since $Q$ is the support function of $P$, this says precisely that $q R(P) \subseteq P$.
The iterates of any non-zero point of $P$ under $q R$ have dense directions, so $0$ is interior to $P$.
For each vertex choose a subsequence of the $w_n$ tending to a direction in which this vertex uniquely maximises the scalar product.
For large $n$ on this subsequence the linear terms dominate the constants $c_j$, so each vertex gives a distinct piece of the region.

It remains to count the vertices of $P$.
List them anticlockwise as $v_1, \ldots, v_m$ with indices taken cyclically.
Write $r_j = \norm{v_j}$ and let $\alpha_j \in (0, \pi)$ be the angle from $v_j$ to $v_{j + 1}$.
Since $q R(v_j)$ lies to the left of or on the directed edge from $v_j$ to $v_{j + 1}$, taking determinants gives
\[
   \frac{r_j}{r_{j + 1}} \le \cos \alpha_j + C \sin \alpha_j ,
   \qquad C = \frac{1 - q \cos \theta}{q \sin \theta} .
\]
The function $\cos x + C \sin x$ is concave on the interval in $(0, \pi)$ where it is positive.
Since the ratios on the left have product one and the angles sum to $2\pi$, the arithmetic-geometric mean inequality and concavity give
\[
    1 \le \cos(2\pi/m) + C \sin(2\pi/m) .
\]
Thus
\[
    \frac{\pi}{m} < \tan(\pi/m) \le C
       = \frac{r^2 - \rho \realpart(\lambda)}{\rho \imagpart(\lambda)}
       \le \frac{5 N^2 + 3}{2 (N^2 - 1) N} \le \frac{3}{N} ,
\]
whence $m > N$.
\end{proof}

\section{Termination over the integers}\label{sec:integers}

Over $\Z$ termination is undecidable even for fixed $d$ and $k$~\cite[Corollary~5]{KOWIntegers2026}.
What happens to \Cref{cor:increment-test} if we require the increment to come from an integer transition?
Write
\[
    \Delta_{\Z}(K) = \{x' - x \colon (x, x') \in K \cap \Z^{2d}\}.
\]
For the loops in that reduction we always have $\Delta_{\Z}(K) \cap W = \varnothing$, including when there exists an infinite integer run.

Indeed, one variable $L$ satisfies $L' = L$, and every other variable $q$ satisfies $-L \le q \le L$.
Every increment has $L$-coordinate zero.
If $K$ is non-empty, the homogeneous bounds $-L \le q \le L$ hold on $W$, so its only vector with $L$-coordinate zero is the zero vector.
An integer transition with zero increment is impossible.
By~\cite[Equation~(9)]{KOWIntegers2026}, one coordinate changes by $2S + 1 - 2\xi_{\mathrm{wait}}$, where $S$ and $\xi_{\mathrm{wait}}$ are integers.
Thus even an infinite periodic integer run need not contain a transition whose increment starts an infinite run of the recession cone.

\section{Methodology and AI use}
The arguments of this paper have been conceived and developed together with AI.
We first asked GPT-6 Astra to solve the termination problem in dimension three, without success.
We then ran an experiment in which agents performed numerical experiments, developed arguments and analysed the literature.
At the end of each stage a managing agent consolidated the findings and started the next stage.
This led to a compression lemma for polyhedral recurrent sets.

We supplied the results of this experiment to GPT-6 Astra together with our own partial results on ranking functions.
We asked it to prove that in dimension three every terminating loop admits a multi-stage ranking function built from rational functions.
To our surprise, this was successful.
Thereafter, together with GPT-6 Astra, we generalised the proof to arbitrary dimension.
From this argument we extracted the decidability proof of the first version of this paper, which does not use ranking functions.

The ranking function results were announced in the previous version of this preprint, and have been developed together with GPT-6.3 Astra.

\bibliographystyle{plainurl}
\bibliography{references}

\end{document}